\documentclass[aps,prb,twocolumn,10pt,floatfix]{revtex4-2} 
\usepackage{graphicx,amsmath,upgreek}
\usepackage[table]{xcolor}
\usepackage{appendix}
\usepackage[breaklinks=true,colorlinks=true,linkcolor=blue,urlcolor=blue,citecolor=blue]{hyperref}

\begin{document}
\title{Optimizing thermoelectrics in the nonlinear quantum transport regime}
\author{Sifan Ding$^1$}
\author{Xiaobin Chen$^{2,3}$}
\email{chenxiaobin@hit.edu.cn}
\author{Yong Xu$^{1,4}$}
\author{Wenhui Duan$^{1,4,5}$}

\affiliation{$^1$State Key Laboratory of Low Dimensional Quantum Physics, Department of Physics, Tsinghua University, Beijing 100084, China\\
$^2$School of Science, Harbin Institute of Technology, Shenzhen 518055, China\\
$^3$Collaborative Innovation Center of Extreme Optics, Shanxi University, Taiyuan 030006, China\\
$^4$Frontier Science Center for Quantum Information, Beijing 100084, China\\
$^5$ Institute for Advanced Study, Tsinghua University, Beijing 100084, China}

\begin{abstract}
Energy conversion efficiency is a key indicator of the improvement of thermoelectric materials. However, the commonly used figure of merit $zT$ to measure the highest achievable energy conversion efficiency for a device is obtained within the linear transport regime. In this work, we use the calculus of variations to optimize the nonlinear thermoelectric efficiency for a thermoelectric generator and a heat pump that have a constant number of electronic transport channels and nonzero phonon heat currents. We show that the optimal thermoelectric efficiency deviates from the Carnot efficiency, and the power output at optimal efficiency is nonzero when the phonon current is finite. In addition, the optimal transmission function under the nonlinear transport regime is also boxcar-shaped, resembling the linear transport case, and its position depends on the number of electronic transport channels, the magnitude of the phonon current, and the average temperature. It is interesting to find that nonlinear transport gives a higher and lower maximum value for the energy conversion efficiency of a thermoelectric generator and a heat pump than those of the linear transport regime, respectively. Our research may help guide the search for best thermoelectrics under the nonlinear transport regime.
\end{abstract}

\maketitle

\section{Introduction}

Thermoelectrics can convert heat to electricity or vice versa. Thus, thermoelectric devices can be used as refrigerators or heat pumps. However, thermoelectric devices are not competitive in efficiency compared to mechanical systems at room temperature or on the macroscale~\cite{Vining_NatMater2009}, so people are seeking highly effective thermoelectrics~\cite{HeJ_Sci2017,xuyong_PRL2014,zhangqian_Nat2024}. The thermoelectric performance of a thermoelectric material is usually characterized by the dimensionless thermoelectric figure of merit, $zT$ \cite{Goldsmid2010,WhitneyPR2017}. Normally, a higher $zT$ guarantees a higher energy conversion efficiency. As $zT\to +\infty$, the thermoelectric efficiency approaches the Carnot efficiency, which is the upper limit, and the output power is vanishingly small~\cite{Whitney2014}.

Much effort has been devoted into the search for high-$zT$ materials \cite{ParkAPR2025,GarmroudiPRX2025}, including finding the best band structures \cite{Markov2019, Hosoi2022,JunsooPark_PRB2022} and lowering dimensions \cite{Hick_1993, Hicks_PRB1993_1DZT,zxl_Nanoscale2015,cxb2013} for optimizing thermoelectric materials theoretically. In 1996, Mahan and Sofo pointed out that the best thermoelectrics can be realized in systems with Dirac delta transport distribution function~\cite{Mahan1996}. Later, Fan et~al. showed numerically that Dirac delta function leads to the largest ZT for normalized transport distribution function and rectangular-shape distribution is the best for bounded transport distribution function~\cite{Fan2011}, which is later confirmed using model analysis~\cite{Zhou2011,Jeong2012} and proved mathematically~\cite{Maassen2021,DingSifan2023}. In particular, R. S. Whitney proved that a boxcar-shaped transmission is the best for a given output power~\cite{Whitney2014}. And Ding et al. revealed the loophole in Mahan and Sofo's derivation~\cite{DingSifan2023}.

Despite the extensive effort put into the search for high-$zT$ materials, the derivation of $zT$ requires Ohm's law and Fourier's law, which are valid in the linear transport regime~\cite{Ioffe1957}. Therefore, optimization of $zT$ towards higher thermoelectric efficiency applies to the linear transport regime in principle. As the temperature difference or electric voltage in a thermoelectric device increases, both the electric and thermal transport would naturally enter the nonlinear transport regime. In addition, negative-differential resistance and resonant tunneling usually occur in nanodevices~\cite{yan2025}, making the I-V curves and thus the Seebeck coefficients nonlinear~\cite{yuzhizhou_PRB2015}. For example, nonlinear thermoelectric response was demonstrated in a metal-connected Au-benzene-Au single molecular junction using nonequilibrium many-body and H\"{u}ckel theories~\cite{Bergfield_ACSNano2010}. Experimentally, a sign reversal of the Seebeck coefficient was observed in a quantum dot beyond the linear response regime, where the temperature difference across the system $\Delta T$ is much larger than the average temperature $T$ of the system ~\cite{Staring_EPL1993}.

In the linear transport regime, the temperature difference across a device is far less than the hot-end temperature ($\Delta T \ll T_{\text h}$), and thus the Carnot efficiency $ \eta^{\text{Carnot}}=\Delta T/T_h \ll 1$, which implies that the thermoelectric efficiency would be very low even if $zT$ is very large~\cite{LeijnsePRB2010}. In the nonlinear transport regime, $zT$ has not been justified and therefore $zT$ may not be suitable for optimizing thermoelectric efficiency. In 2012, Muralidharan \textit{et al.} found that the evaluated trends of the maximum efficiency derived from the nonequilibrium currents deviated considerably from the conventional $zT$-based results in an interacting quantum dot~\cite{Muralidharan_PRB2012}. Recently, Liu et al. reported an optimal experimental efficiency of~6.5\% for a $p$-type SnS crystal with $zT\sim 1$, where $T_{\text c}=295$~K and $\Delta T=480$~K~\cite{LiuShan_Science2025}, for which the optimal efficiency is significantly lower than the optimal efficiency of 14\% calculated using $zT$. It was also shown that $zT\to\infty$ did not give maximal efficiency at given finite power output and thus has little meaning outside the linear regime~\cite{Whitney2014}.

A few works demonstrated that nonlinear effects can enhance efficiency \cite{LeijnsePRB2010,JiangJianhua_PRAppl2017,HeJiaqing_NRP2024,Kodama-PRB2024,Sanchez_CRPHYS2016}. Zebarjadi \textit{et al.} demonstrated that the nonlinear Peltier effect can be used to enhance cooling of thin-film microrefrigerator devices~\cite{Zebarjadi_APL2007}. Fast \textit{et al.} showed that the maximum thermoelectric power can be increased in devices with broken spatial symmetry due to the nonlinear thermoelectric effect~\cite{Fast-PRL2024}. Marchegiani \textit{et al.} demonstrated that  thermoelectric effects between two conductors in the nonlinear regime do not require an explicit breaking of the electron-hole symmetry in systems with electron-hole symmetry~\cite{Marchegiani_PRL2020}. Later, an experimental observation of a bipolar thermoelectric effect in tunnel junctions between two different superconductors subject to nonlinear thermal gradients was reported by Germanese \textit{et al.}~\cite{Germanese_NatNanotech2022}. The nonlinear thermoelectric effect can also be utilized to harvest power from temperature fluctuations~\cite{ArisawaNC2024}. Particularly,  Whitney proposed a nonlinear optimization procedure for finite power output and demonstrated that the optimal transmission function is a boxcar function if phonon heat currents are zero and a step function if phonon heat currents are extremely large~\cite{Whitney2014,whitney_PRA2023}  and derived three fundamental bounds on nonlinear dc transport~\cite{Whitney_PRB2013nonlinear}. As pointed out by Benenti \textit{et al.}, the presence of the phonons has significant effect on the  efficiency at maximal output.~\cite{Whitney_PRB2015,WhitneyPR2017}
 A natural question is what the optimal transmission function is for systems with a finite phonon heat current. For any condition deviating from optimal Carnot efficiency, such as when phonons are included, the output power at optimal efficiency is expected to remain finite. To the best of our knowledge, optimization of thermoelectric efficiency in systems with finite phonon heat current in the nonlinear transport regime has not been investigated before.

\begin{figure}
    \centering
    \includegraphics[width=\linewidth,bb=0 0 1200 700]{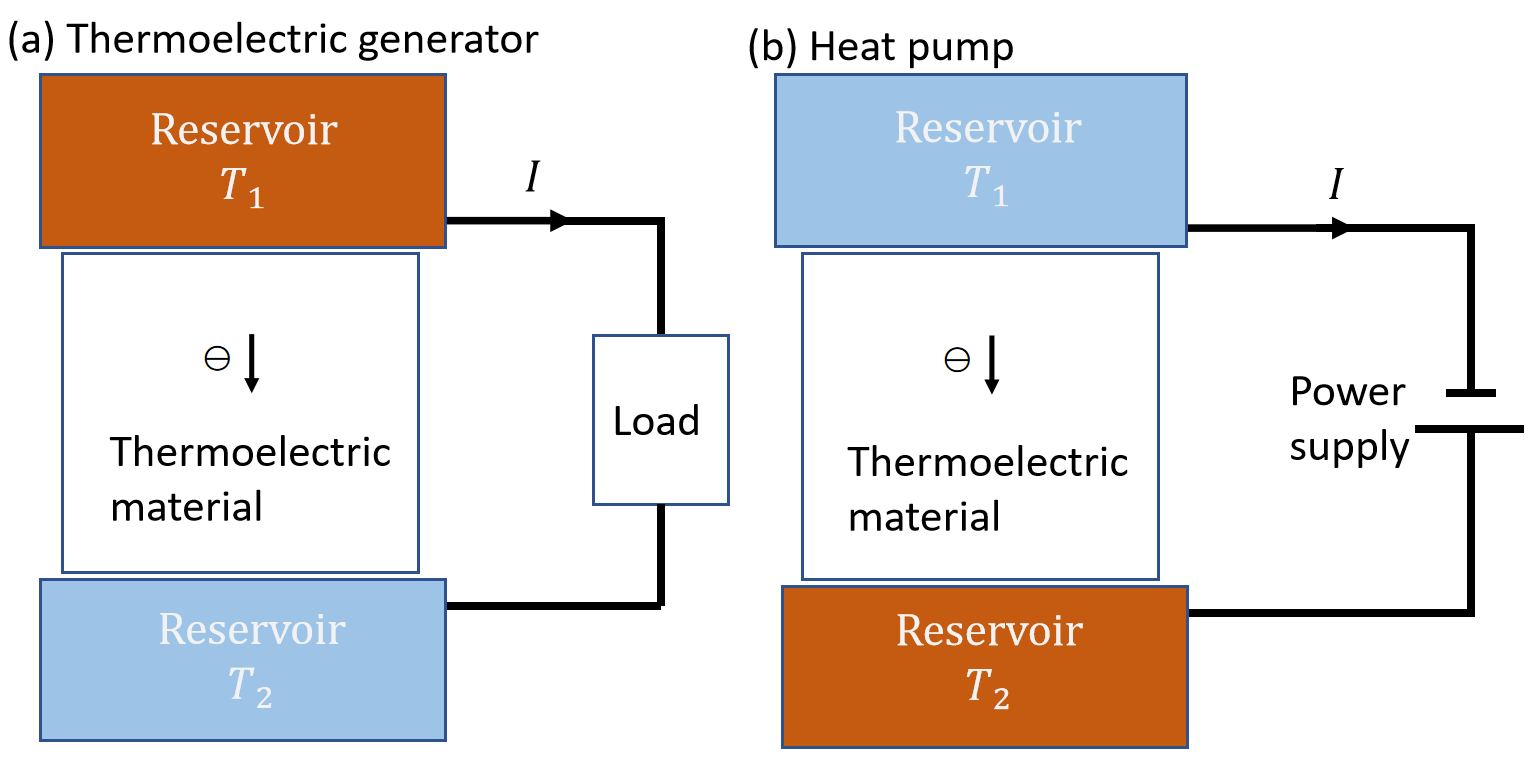}
    \caption{Schematic plots of (a) a thermoelectric generator and (b) a heat pump. A thermoelectric material is sandwiched between two reservoirs with temperatures $T_1$ and $T_2$, respectively. The charge carriers are assumed to be electrons and vertical black arrows in (a) and (b) indicate the flow of electrons.}
    \label{fig:circuit}
\end{figure}

In this work, we optimize the thermoelectric efficiency of a thermoelectric generator and a heat pump that have a finite number of electronic transport channels and nonzero phonon heat currents within the nonlinear transport regime using the calculus of variations. We prove that the optimal transmission function for a thermoelectric system under nonzero phonon conduction is boxcar-shaped in the nonlinear transport regime using the calculus of variations. In addition, we show that the corresponding bandwidth and output power at optimal thermoelectric efficiency are nonzero. Further, we demonstrate that the maximum value of nonlinear thermoelectric efficiencies for a thermoelectric generator and a heat pump are higher and lower than the ones within the linear transport regime, respectively.

The rest of the paper is organized as follows. In Sec.~\ref{sec:theory}, we present the derivation for best thermoelectrics in the nonlinear regime. Numerical results are given in Sec.~\ref{sec:results}. Finally, a conclusion is drawn in Sec.~\ref{sec:conclusion}.

\section{Theory}\label{sec:theory}
Within the linear transport regime, the optimized thermoelectric conversion efficiency is determined by the figure of merit $zT$ \cite{DingSifan2023}. Therefore, optimization over $zT$ is enough to achieve better thermoelectric conversion efficiencies within the linear transport regime. In the nonlinear transport regime, however, $zT$ is invalid and the optimization should be carried out directly based on the energy conversion efficiency. In the following, we derive the energy conversion efficiencies for thermoelectric quantum generators and heat pumps based on the Landauer-B\"uttiker formulism.

\subsection{Thermoelectric transport}
Schematic plots for a one-leg thermoelectric generator and a one-leg heat pump are shown in Fig. \ref{fig:circuit}. In thermoelectric generators, a thermoelectric material is settled between two reservoirs, which are in thermal equilibrium at temperatures $T_1$ and $T_2$ ($T_1>T_2$), respectively. While, in a heat pump, $T_1<T_2$. In this work, we focus on mesoscopic
thermoelectric generators and heat engines. So, $T_1$ and $T_2$ are the temperatures of the electrons/phonons coming from reservoir 1 and 2, respectively. For concreteness, we do not address here regimes where the electrons can thermally decouple from the phonons \cite{Giazotto_RMP2006}. Without loss of generality, we assume that the Seebeck coefficient of the thermoelectric material is negative ($S<0$) and the main charge carriers are electrons throughout this work.  

To calculate the thermoelectric currents between two reservoirs (Fig.~\ref{fig:circuit}), the thermoelectric material can be treated as the scattering region, and the Landauer formula can be adopted. The net charge current is \cite{Dattabook,cxb2013}:
\begin{equation}
I = \frac{e}{h}\int_{-\infty}^\infty[f_1(\epsilon)-f_2(\epsilon)]\mathcal{T}(\epsilon)\,\mathrm{d}\epsilon,\label{eq:I}
\end{equation}
where $e>0$ is the elementary charge, $h$ is the Planck constant, and $\mathcal{T}(\epsilon)\ge0$ is the transmission function (including spin degeneracy). $f_1$ and $f_2$ are the Fermi-Dirac distributions of the two reservoirs and are defined as
\begin{align}
f_\alpha(\epsilon)&=\frac{1}{1+e^{(\epsilon-\mu_\alpha)/k_\text{B}T_\alpha}},\,
\end{align}
where $k_\text{B}$ is the Boltzmann constant, $\mu_\alpha$ is the chemical potential of reservoir $\alpha$, and $\alpha=1,2$.
Equation \eqref{eq:I} describes both the linear and the nonlinear transport. For the linear transport case, $f_1(\epsilon)-f_2(\epsilon)$ can be expanded linearly as $(\textrm{d}f/\textrm{d}\mu)\Delta \mu+(\textrm{d}f/\textrm{d}T)\Delta T$, where the former reduces to $I=G\Delta V$ with $G$ the electric conductance and $\Delta V$ the voltage between two reservoirs, defining the charge conductance $G(T)$ of the Onsager matrix.

The heat current carried by the electrons coming from reservoir 1 is \cite{Dattabook,Yamamoto_PRE2015,cxb_small2018}:
\begin{equation}
J_\text{e}=\frac{1}{h}\int_{-\infty}^\infty[f_1(\epsilon)-f_2(\epsilon)](\epsilon-\mu_1)\mathcal{T}(\epsilon)\,\mathrm{d}\epsilon.\label{eq:Je}
\end{equation}
where $\epsilon$ is the energy of electrons. Similarly to Eq.~\eqref{eq:I}, Equation~\eqref{eq:Je} is valid within both the linear and nonlinear transport regime.

Suppose that the phonon heat conductance is $K_\text{ph}$, then the total heat current from reservoir 1 to reservoir 2 is
\begin{equation}
    J = J_\text{e} +(T_1-T_2)K_\text{ph}. \label{eq:J}
\end{equation}
If $J>0$, the total heat current flows from reservoir 1 to 2. If $J<0$, the total heat current flows in the opposite direction. Normally, the phonon thermal conductance depends on the average temperature. In addition, optimizing the electronic transmission function may also change phonon conduction for a given material or structure. It is possible to manipulate the phonon heat current independently from the electronic part~\cite{Hu2025}. For a general optimization, we just focus on the transmission of electrons under a given phonon conduction. Therefore, $K_\text{ph}$ is treated as a parameter in this work. For a particular system, dependence of phonon conduction on the temperature and electrons should be carefully taken into consideration.

In the following, we deduce the optimal transmission function for the best thermoelectric efficiency for systems with $M$ transport channels within the nonlinear transport regime to obtain the maximum value of the energy conversion efficiency. For this purpose, we discuss two scenarios, \textit{i.e.,} thermoelectric generators and heat pumps.

\subsection{Thermoelectric Generators}

In a thermoelectric generator as shown in Fig. \ref{fig:circuit}(a), the temperature difference induces charge flows in the circuit, effectively powering the electric load. As a result, heat is converted to electricity. Therefore,  there is an effective chemical potential difference between the two ends of the material or the two reservoirs in our framework. As a consequence, we have
\begin{align}
\mu_2=\mu_1+eU,   \label{eq:U}
\end{align}
where $U$ is the voltage between the two reservoirs. For the case of $S<0$, $U$ is positive. Then, the output electric power is
\begin{align}
P=UI.
\end{align}

The efficiency of a thermoelectric heat engine can be defined generally as the ratio of the output electric power over the total heat current as \cite{Goldsmid2010,Whitney2014}:
\begin{equation}
\eta_\mathrm{g}=\frac{UI}{J}.\label{eq:gen_J}
\end{equation}
To find the best transmission function $\mathcal{T}(\epsilon)$ that maximizes the efficiency $\eta_\mathrm{g}$, we can apply the calculus of variations, \textit{i.e.} give a infinitesimal variation $\delta\mathcal{T}(\epsilon)$ to function $\mathcal{T}(\epsilon)$, and inspect the benefit that $\eta_\mathrm{g}$ gains from this tiny variation~\cite{DingSifan2023}. From Eqs.~\eqref{eq:I} and \eqref{eq:Je}, we obtain
\begin{subequations}
\begin{align}
  {\delta}I = &\frac{e}{h}\int_{-\infty}^\infty[f_1(\epsilon)-f_2(\epsilon)]\delta\mathcal{T}(\epsilon)\,\mathrm{d}\epsilon,\\
    {\delta}J_e=&\frac{1}{h}\int_{-\infty}^\infty[f_1(\epsilon)-f_2(\epsilon)](\epsilon-\mu_1)\delta\mathcal{T}(\epsilon)\,\mathrm{d}\epsilon.
\end{align}\label{eq:delta_current}
\end{subequations}
Supposing that $\delta\mathcal{T}(\epsilon)$ is small enough so that the variations in $J_e$ and $I$ are also very small, \textit{i.e.}, ${\delta}J_e{\ll}J_e$ and ${\delta}I{\ll}I$. Then, the variation of $\eta_\mathrm{g}$ up to the first order of ${\delta}\mathcal{T}(\epsilon)$ can be acquired as
\begin{align}
  \delta\eta_\mathrm{g}&{\approx}U\left(\frac{{\delta}I}{J}-\frac{I}{J^2}{\delta}J_e\right) \cr
  &=\frac{U}{hJ^2}\int_{-\infty}^{\infty}g_\mathrm{g}(\epsilon)\delta\mathcal{T}(\epsilon)\,\mathrm{d}\epsilon, \label{eq:detlaEtag}
\end{align}
where
\begin{equation}
g_\text{g}(\epsilon)\equiv[f_1(\epsilon)-f_2(\epsilon)][eJ-(\epsilon-\mu_1)I].
\end{equation}
Our goal is to maximize the efficiency $\eta_{\text g}$  by varying the transmission function $\mathcal{T}(\epsilon)$. Variation of $\eta_{\text g}$ caused by the variation of transmission function ($\delta\mathcal{T}(\epsilon)$) is shown in Eq.~\eqref{eq:detlaEtag}. According to Eq.~\eqref{eq:detlaEtag}, a positive $\delta\mathcal{T}(\epsilon)$ increases $\eta_\mathrm{g}$ if $g_\mathrm{g}(\epsilon)>0$, and a negative $\delta\mathcal{T}(\epsilon)$ increases $\eta_\mathrm{g}$ if $g_\mathrm{g}(\epsilon)<0$.
 Supposing that the number of electronic transport channels is $M$, which means that $\mathcal{T}(\epsilon){\le}M$, we have the optimal transmission as
\begin{align}
\mathcal{T}(\epsilon)=\begin{cases}
  M, &\text{ if } g(\epsilon)>0,\\
  0, &\text{ if } g(\epsilon)\le0.
\end{cases}
\end{align}
Notice that $g_\mathrm{g}(\epsilon)$ has two zero points $\epsilon_{0,1}$, which are determined by $f_1(\epsilon)-f_2(\epsilon)=0$ and $eJ-(\epsilon-\mu_1)I=0$, respectively, as

\begin{subequations}
\begin{align}
\epsilon_0&=\mu_1+eU/(1-T_2/T_1), \label{eq:e0}\\
\epsilon_1&=\mu_1+eJ/I.
\end{align}\label{eq:zero_points}
\end{subequations}
According to the second law of thermodynamics, the efficiency of heat engines can never exceed the Carnot efficiency \cite{Ewing1910}:
\begin{align}\label{eq:etag}
\eta_\mathrm{g}\le \eta^\text{Carnot},
\end{align}
with
\begin{align}\label{eq:Carnot}
\eta^\text{Carnot}=1-T_2/T_1.
\end{align}
Combining Eqs.~\eqref{eq:gen_J}, ~\eqref{eq:e0} and \eqref{eq:etag}, we obtain
\begin{align}
   \epsilon_0
   &\le \mu_1+eU/\eta_g=\epsilon_1.
\end{align}

Then, we have
\begin{align}
g_\text{g}(\epsilon)\begin{cases}
  \ge 0,&\text{ if } \epsilon_0\le \epsilon \le  \epsilon_1,\\
  < 0,&\text{ elsewhere.}
\end{cases}
\end{align}
Thus, the optimal transmission function for a system with reservoir temperatures $T_1$, $T_2$, and $M$ transport channels has the form
\begin{equation}
\mathcal{T}(\epsilon)=\begin{cases}
  M, &\text{ if } \epsilon_0\le\epsilon\le\epsilon_1,\\
  0, &\text{ elsewhere.}
\end{cases}\label{eq:opt_transmission}
\end{equation}

Based on calculus of variations, we have proven that the optimal transmission for a thermoelectric generator with $M$ electronic transport channels and nonzero phonon heat current is still a box-shaped function, which is consistent with the results under linear transport regime with phonon conduction~\cite{DingSifan2023,Fan2011,Maassen2021}. It is interesting to point out that the optimal transmission function that maximizes the energy conversion efficiency under a given output power is also boxcar-shaped~\cite{Nartowt_PRB2013, Whitney2014,Whitney2015}. Such boxcar-shaped transmission functions can be realized using superlattices~\cite{Karbaschi_PRB2016}, one-dimensional atomic chains, and topological materials~\cite{DingSifan2023}. 

Because $\epsilon_0$ and $\epsilon_1$ depend on $U$ according to Eq.~\eqref{eq:zero_points}, there remains an implicit parameter $U$ in Eq.~\eqref{eq:opt_transmission} to be determined. For a thermoelectric generator, the presence of inequivalent $T_{1,2}$ ($T_1>T_2$) induces a thermoelectric potential and thus charge flows in the circuit. By varying the electric load $R$, the voltage $U$ exerted on the electric load varies too. Thus, the thermoelectric efficiency for the thermoelectric generator can be optimized by varying the electric load, or rather the voltage $U$ using
\begin{align}
\partial_U\eta_\mathrm{g}=0.
\end{align}
In the work of Ref.~[\onlinecite{Whitney2014}], the optimal efficiency in the nonlinear regime under a given output power was studied with special attention to zero infinitely large phonon conduction, so the voltage is determined self-consistently. In this work, we investigate the optimal efficiency under a finite phonon current in the nonlinear regime, and the voltage is optimized by maximizing the efficiency. Compared to the work of Ref.~[\onlinecite{Mahan1996}], which also maximize the efficiency, this work focuses in the nonlinear regime.

Substituting Eq.~\eqref{eq:gen_J} into the above equation and using Eqs.~\eqref{eq:U} and \eqref{eq:zero_points}, we get
\begin{equation}
  hJ+\frac{eU}{k_\text{B}T_2}\int_{-\infty}^{\infty}f_2(\epsilon)[1-f_2(\epsilon)](\epsilon-\epsilon_1)\mathcal{T}(\epsilon)\,\mathrm{d}\epsilon=0.\label{eq:partial_mu}
\end{equation}
In deriving Eq.~\eqref{eq:partial_mu}, $\mu_2$ is replaced by $\mu_1+eU$ using Eq.~\eqref{eq:U}. In this way, the efficiency $\eta_{\text g}$ depends on $\epsilon_0$, $\epsilon_1$, $\mu_1$, and $U$. Note that $\mu_1$ and $U$ are independent variables.
Furthermore, by substituting Eqs.~\eqref{eq:Je} and \eqref{eq:opt_transmission} into Eqs.~\eqref{eq:I} and \eqref{eq:J}, respectively, we obtain the total heat current and the charge current as functions of $\epsilon_0$ and $\epsilon_1$ as:
\begin{subequations}
\begin{align}
  J(\epsilon_0,\epsilon_1)=&(T_1-T_2)K_\text{ph}+\cr
  &\frac{M}{h}\int_{\epsilon_0}^{\epsilon_1}[f_1(\epsilon)-f_2(\epsilon)](\epsilon-\mu_1)\,\mathrm{d}\epsilon,\\
  I(\epsilon_0,\epsilon_1)=&\frac{eM}{h}\int_{\epsilon_0}^{\epsilon_1}[f_1(\epsilon)-f_2(\epsilon)]\,\mathrm{d}\epsilon.
\end{align}\label{eq:current_e0e1}
\end{subequations}
Then, combining Eqs.~\eqref{eq:gen_J}\eqref{eq:opt_transmission}\eqref{eq:current_e0e1} with Eqs.~\eqref{eq:zero_points} and \eqref{eq:partial_mu}, we acquire equations for $\epsilon_0, \epsilon_1$ and $U$ as:
\begin{subequations}
\begin{align}
  \epsilon_0&=\mu_1+eU/(1-T_2/T_1),\\
  \epsilon_1&=\mu_1+eJ(\epsilon_0, \epsilon_1)/I(\epsilon_0, \epsilon_1),\\
  \begin{split}
    hJ(\epsilon_0, \epsilon_1)&+\frac{eUM}{k_\text{B}T_2}\times\\
    \int_{\epsilon_0}^{\epsilon_1}f_2(\epsilon)&[1-f_2(\epsilon)](\epsilon-\epsilon_1)\,\mathrm{d}\epsilon=0.
  \end{split}
\end{align}\label{eq:gen}
\end{subequations}

With the information of the temperature ratio $T_2/T_1$ and phonon thermal conductance per electron channel $K_\text{ph}/M$, we can solve Eq.~(\ref{eq:gen}) for $\epsilon_0$, $\epsilon_1$, and $U$ numerically. As a consequence, the optimal transmission function and optimal efficiency for the thermoelectric generator are finally obtained.

\textbf{Analytical results.} We note that Eqs.(~\ref{eq:current_e0e1}-\ref{eq:gen}) can be generalized to systems with arbitrary density of modes, \textit{i.e.}, $M=M(\epsilon)$, by absorbing $M(\epsilon)$ into the integrals of $I$ and $J$. For constant $M$ transport channels, Eqs.~(\ref{eq:current_e0e1}a-b) have analytical solutions as:

\begin{align}
I({\epsilon_0},{\epsilon_1}) &=  \frac{{eM}}{h}[{F_1}({\epsilon_0},{\epsilon_1}) - {F_2}({\epsilon_0},{\epsilon_1})],\label{eq:I_closedForm}\\
  \begin{split}
 J({\epsilon_0},{\epsilon_1}) &= {K_{ph}}\left( {{T_1} - {T_2}} \right) + \frac{M}{h}[ {G_1}\left( {{\epsilon_0},{\epsilon_1}} \right) - {G_2}\left( {{\epsilon_0},{\epsilon_1}} \right) \\
&-\left( {{\mu _2} - {\mu _1}} \right){F_2}( {{\epsilon_0},{\epsilon_1}} ) ],
\end{split}
\end{align}

with
\begin{equation}
\begin{split}
{F_n}\left( {{\epsilon _0},{\epsilon _1}} \right) &\equiv  \int\limits_{{\epsilon _0}}^{{\epsilon _1}} {{f_n}(\epsilon)d\epsilon} \\
& =  - {k_B}{T_n}\ln \left( {1 + {e^{ - ({\epsilon _1} - {\mu _n})/{k_B}{T_n}}}} \right)\\
&+ {k_B}{T_n}\ln \left( {1 + {e^{ - ({\epsilon _0} - {\mu _n})/{k_B}{T_n}}}} \right),
\end{split}
\end{equation}
and
\begin{align}
\begin{array}{l}
{G_n}\left( {{\varepsilon _0},{\varepsilon _1}} \right) \equiv \int\limits_{{\varepsilon _0}}^{{\varepsilon _1}} {\left( {\varepsilon  - {\mu _1}} \right){f_n}(\varepsilon )d} \varepsilon \\
 = \left. {\left[ {\frac{1}{{\beta _n^2}}{\rm{L}}{{\rm{i}}_2}\left( { - {e^{ - {\beta _n}x}}} \right) - \frac{x}{{{\beta _n}}}\ln \left( {1 + {e^{ - {\beta _n}x}}} \right)} \right]} \right|_{{x_0} = {\varepsilon _0} - {\mu _n}}^{{x_1} = {\varepsilon _1} - {\mu _n}}
\end{array}
\end{align}
Here, Li$_2(z)$ is the dilogarithm function and $\beta_n=1/k_{\text B}T_n$, . The integral in Eq.~(\ref{eq:gen}c) also has an analytical solution and Eq.~(\ref{eq:gen}c) can be reduced to

\begin{align}
\begin{array}{ll}
0 =& h{K_{ph}}\left( {{T_1} - {T_2}} \right) + M\left[ {{G_1}\left( {{\epsilon_0},{\epsilon_1}} \right) - {G_2}\left( {{\epsilon_0},{\epsilon_1}} \right)} \right]\\
 &+ eUM{f_2}(\epsilon_0)\left( {{\epsilon_0} - {\epsilon_1}} \right).
\end{array}
\end{align}

Although $\mu_1$ is also a parameter to this problem, the shape of the optimal transmission function does not depend on $\mu_1$. The independency can be clarified as follows: suppose $\mathcal{T}(\epsilon)$ is the optimal transmission function for the system, where the chemical potential of reservoir 1 is $\mu_1$ and voltage drop is $U$; then, $\mathcal{T}(\epsilon-\Delta\mu)$ must be the optimal transmission for the same system with reservoir 1 in $\mu_1+\Delta\mu$ and voltage $U$. Therefore, changing $\mu_1$ is equivalent to changing the zero-point reference energy, and the specific value of $\mu_1$ does not change the optimal efficiency $\eta_g$.

\subsection{Thermoelectric Heat Pumps}

In a thermoelectric heat pump as shown in Fig. \ref{fig:circuit}(b), $T_1<T_2$ and the chemical potentials of two reservoirs $\mu_{1,2}$ can be written as
\begin{align}
\mu_2=\mu_1-eU,
\end{align}
where $U>0$.

The efficiency of a thermoelectric heat pump can be defined as the ratio of pumped heat over the input power \cite{Whitney2014, Goldsmid2010}:
\begin{equation}
\eta_\mathrm{p}=\frac{J}{UI}.
\end{equation}
Similarly, we apply the calculus of variations to determine the form of the best transmission function and by optimize $U$ to obtain the final results.

Similarly to a thermoelectric generator, we can derive the following equations (See Appendix A for a full derivation):
\begin{subequations}
\begin{align}
  \epsilon_0&=\mu_1-eU/(1-T_2/T_1),\\
  \epsilon_1&=\mu_1+eJ(\epsilon_1, \epsilon_0)/I(\epsilon_1, \epsilon_0),\\
  \begin{split}
    hJ(\epsilon_1, \epsilon_0)&+\frac{(\mu_1-eU)M}{k_\text{B}T_2}\times\\
    \int_{\epsilon_1}^{\epsilon_0}f_2(\epsilon)&[1-f_2(\epsilon)](\epsilon-\epsilon_1)\,\mathrm{d}\epsilon=0,
  \end{split}
\end{align}\label{eq:pumpMain}
\end{subequations}
where
\begin{equation}\label{eq:Jp}
  J(\epsilon_1,\epsilon_0)=\frac{M}{h}\int_{\epsilon_1}^{\epsilon_0}[f_1(\epsilon)-f_2(\epsilon)](\epsilon-\mu_1)\mathrm{d}\epsilon+(T_1-T_2)K_\text{ph}.
\end{equation}
By solving Eqs.~\eqref{eq:pumpMain}, we can determine $\epsilon_0$, $\epsilon_1$, $U$, and thus the optimal transmission function and optimal efficiency for the heat pump.

\section{Results and Discussion}\label{sec:results}
For a thermoelectric generator/heat pump (Fig.~\ref{fig:circuit}) with $M$ transport channels and phonon heat conductance $K_\text{ph}$, we solve Eq.~\eqref{eq:gen}/Eq.~\eqref{eq:pump} for the optimal transport window $(\epsilon_0,\epsilon_1)$/$(\epsilon_1,\epsilon_0)$  and the corresponding optimal voltage $U$.
For brevity, the average chemical potential $\mu_\text{m}=(\mu_1+\mu_2)/2$ and the average temperature $T_\text{m}=(T_1+T_2)/2$ are chosen as the reference energy and temperature, respectively. In addition, $\mu_\text{m}$ is set to be zero, and so $\mu_1=-\mu_2=\mp eU/2$ for the thermoelectric generator and the heat pump, respectively.

In our previous work regarding the best thermoelectrics in the linear transport regime, we show that the unitless quantity $M_0/\beta$, where $M_0$ is the number of electronic transport channels and $\beta=K_\text{ph}\cdot h/k_\text{B}^2T_\text{m}$ is the unitless lattice thermal conductance, is the key factor for $zT$~\cite{DingSifan2023}. $M_0/\beta$ represents the ratio of electron conduction to phonon conduction, corresponding to $M/\beta=Mk_\text{B}^2T_\text{m}/hK_\text{ph}$ in this work. Noting that the average temperature $T_\text{m}$ varies as $T_2/T_1$ changes, we present the results of the nonlinear case versus $MT_\text{m}/K_\text{ph}$ (in the unit of $h/k_\text{B}^2$) in the following figures. For a 1D chain with $M=2$ and room-temperature phonon conductance of 0.0306 nW/K, $MT_\text{m}/K_\text{ph}\approx 5.65 h/k_\text{B}^2$ for $T_m=300$~K~\cite{DingSifan2023}. For a pristine (6,6) CNT with $M=4$ transport channels and calculated room-temperature phonon conductance of 3.45 nW/K~\cite{cxb2013}, the corresponding $MT_\text{m}/K_\text{ph}$ is approximately $0.10 h/k_\text{B}^2$ at 300~K.
Optimized data within the linear transport regime for a thermoelectric generator are also obtained [See Appendix B and Ref.~\onlinecite{DingSifan2023}] and shown using solid black lines for comparison in the following figures.

\subsection{Thermoelectric Generator}
\begin{figure}
    \centering
    \includegraphics[width=\linewidth]{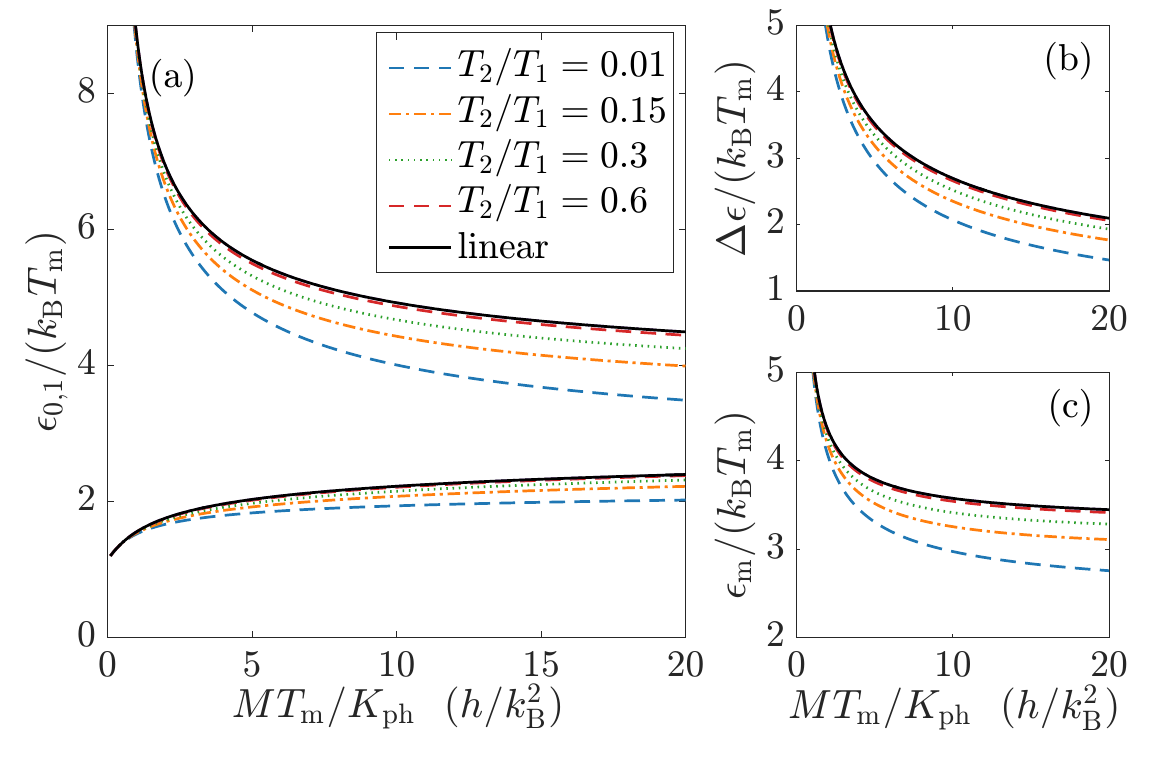}
    \caption{(a) Optimal transport window $[\epsilon_0,\epsilon_1]$ with $\epsilon_0<\epsilon_1$, (b) optimal width of the transport window $\Delta\epsilon$, and (c) the center of the optimal transport window $\epsilon_\text{m}$ versus  $MT_\text{m}/K_\text{ph}$ for the thermoelectric generator in Fig.~\ref{fig:circuit} under various $T_2/T_1$.}
    \label{fig:gen_e0e1}
\end{figure}

In Sec. II, we have proven that the optimal transmission function is a boxcar function, which is consistent with the results of the linear transport case. Then, the difference between the nonlinear and linear results lies in the optimal positions ($\epsilon_\text{0,1}$) of the boxcar function. In Fig.~\ref{fig:gen_e0e1}, we plot the positions $\epsilon_0$, $\epsilon_1$, the bandwidth $\Delta\epsilon=\epsilon_1-\epsilon_0$, and the middle-point position $\epsilon_\text{m}=(\epsilon_1+\epsilon_0)/2$ of the optimal transport window $[\epsilon_0,\epsilon_1]$ versus $MT_\text{m}/K_\text{ph}$ for various cases of $T_2/T_1$. The energies are scaled by $k_\text{B}T_\text{m}$, where $T_1$ and $T_2$ are uniquely determined by $T_m$ and the ratio $T_2/T_1$.

As shown in Fig.~\ref{fig:gen_e0e1}(a), when $K_\text{ph}$ is large enough so that $MT_\text{m}/K_\text{ph}\to 0$, linear and nonlinear results coincide with each other for all $T_2/T_1$ including $T_2/T_1=0.01$; Meanwhile, the optimal transport window is a step function with $\epsilon_0\approx1.145 k_\textrm{B}T_\textrm{m}$, which agrees well with previous results~\cite{Maassen2021} and can be supported by an asymptotic analysis of Eq.~\eqref{eq:gen} (see Appendix C). This result can be attributed to the reason that the heat current $J\approx (T_1-T_2)K_{\textrm{ph}}$ if phonon thermal conduction dominates, and the  energy conversion efficiency is maximum when the output power $P$ is maximum, which occurs when the transmission function is a step function~\cite{Whitney2014,Maassen2021}.
From this convergence of results under various $T_2/T_1$, we can conclude that nonlinear effects in systems with dominating phonon thermal conduction ($K_\text{ph}\gg Mk_\text{B}^2T_\text{m}/h$) can be safely neglected.

 The variation of the optimal transport window with $T_2/T_1$ implies the variation of the optimal transport window with the temperature difference $\Delta T$, which has no impact on the optimal $\mathcal T(\epsilon)$ in the linear transport regime (See Appendix D).
This dependence is due to the fact that $T_1-T_2$ is present in Eq.~\eqref{eq:gen}.
As $T_2/T_1$ decreases from 1 to 0.01, which means that the significance of the nonlinear transport effect increases, the deviation of the optimal $\epsilon_0$ and $\epsilon_1$ from the linear ones increases. Particularly, the deviation of $\epsilon_1$ is more significant than $\epsilon_0$. It is worth noting that we solve the optimal transmission function under given $M$, $T_1$, $T_2$, and $K_{\textrm {ph}}$. For a specific system, electronic transmission is also affected by voltages and temperature differences~\cite{ChristenEPL1996, SanchezPRL2013, MeairJPCM2013}; therefore, optimization for a particular material or structure is much more complex.

To find out whether the nonlinear effect is significant or not, we check the variation of the width $\Delta \epsilon=\epsilon_1-\epsilon_0$ and position of the optimal transport window as $T_2/T_1$ varies. Position of the optimal transport window can be characterized by the middle point of the optimal transport window $\epsilon_m$.
As depicted in Fig.~\ref{fig:gen_e0e1}(b-c), the width and position of the optimal transport window for $T_2/T_1=0.6$ are almost the same as those obtained from linear theories. The discrepancy between results from nonlinear and linear theories manifests when $T_2/T_1=0.3$ and gets larger for smaller $T_2/T_1$. $T_2/T_1$ comparable with 0.3, for example $T_2=295$~K and $\Delta T=480$~K, is common in experiments~\cite{LiuShan_Science2025}. For $T_2/T_1=0.01$, the discrepancy is remarkable; For example, the optimal transport window shrinks to about 76\% of the ones obtained from linear theories when $MT_\text{m}/K_\text{ph}=10h/k_\text{B}^2$. As $T_2/T_1$ decreases, generally, the optimal width of the transport window $\Delta \epsilon$ decreases and the optimal transport window moves toward $\mu_\text{m}$. For extremely large $K_\text{ph}$, both $\Delta \epsilon$
and $\epsilon_\textrm{m}$ change little with $T_2/T_1$. In other words, the nonlinear effect is significant for $T_2/T_1\leq 0.3$.

\begin{figure}[tp]
  \centering
  \includegraphics[width=\linewidth]{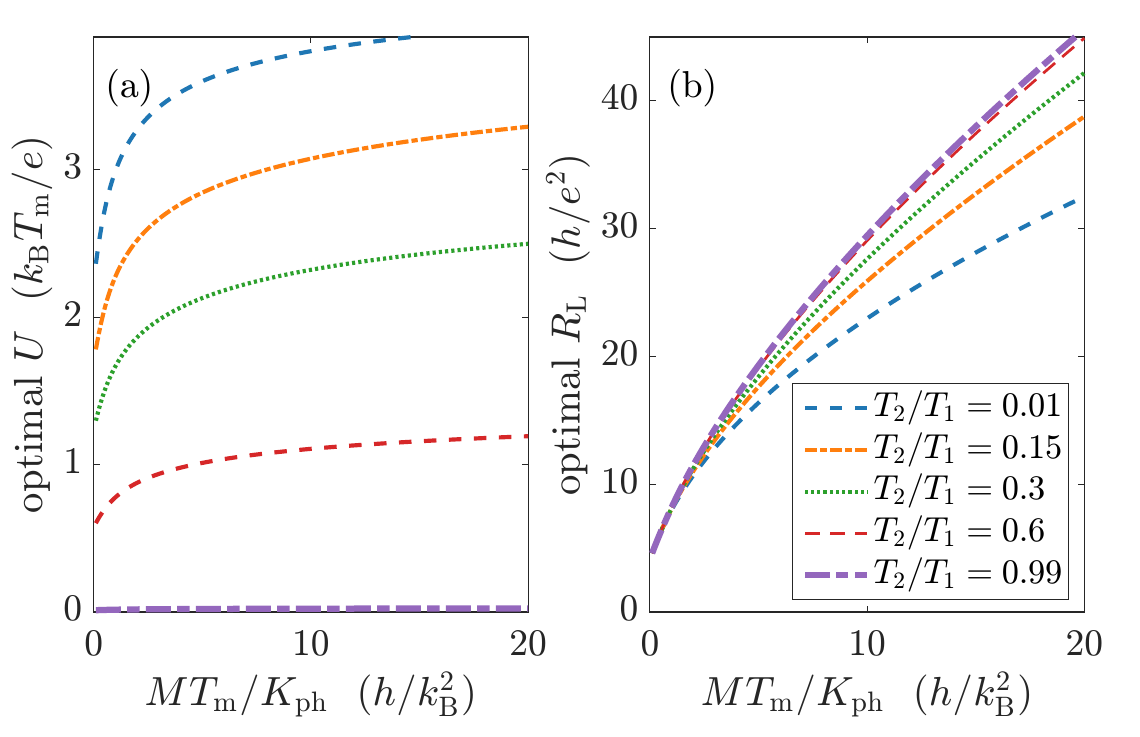}
  \caption{(a) Optimal voltage $U$ and (b) the corresponding load resistance $R_\text{L}$ versus  $MT_\text{m}/K_\text{ph}$ for the thermoelectric generator under various $T_2/T_1$.}
  \label{fig:gen_UR}
\end{figure}

The most important question is whether the output power $P$ is zero under the maximum energy-conversion efficiency because it is proven to be zero in systems achieving the Carnot efficient~\cite{Whitney2014} and in systems without considering phonon conduction~\cite{Nartowt_PRB2013}. Firstly, we obtain the optimal voltage $U$ and demonstrate in Fig. \ref{fig:gen_UR}(a).
It is worth noting that the output voltage $U$ is nearly zero for $T_2/T_1=0.99$. The vanishing output voltage is consistent with the fact that a vanishing temperature difference leads to vanishing output power. It is also shown that the optimal $U$ generally increases as $MT_\text{m}/K_\text{ph}$ increases, implying that increasing the average temperature and/or reducing phonon conductance can increase the optimal output voltage. In addition, as $T_2/T_1$ decreases, the optimal output voltage rises. However, the increment gained from the increase of $MT_\text{m}/K_\text{ph}$ is much less than that from the increase of the temperature difference. The corresponding optimal load resistance $R_\text{L}$ can be calculated using $R_\text{L}=U/I$ with the optimal voltage $U$ and electrical current $I$. Further as shown in Fig. \ref{fig:gen_UR}(b), $R_\text{L}$ increase as $MT_\text{m}/K_\text{ph}$ increases, similarly to the behaviors of $U$. From these variations, one may conclude that entering the nonlinear regime is more effective for increasing the optimal output voltage $U$ than manipulating $MT_\text{m}/K_\text{ph}$ through the average temperature or phonon currents.

\begin{figure}[tp]
  \centering
  \includegraphics[width=\linewidth]{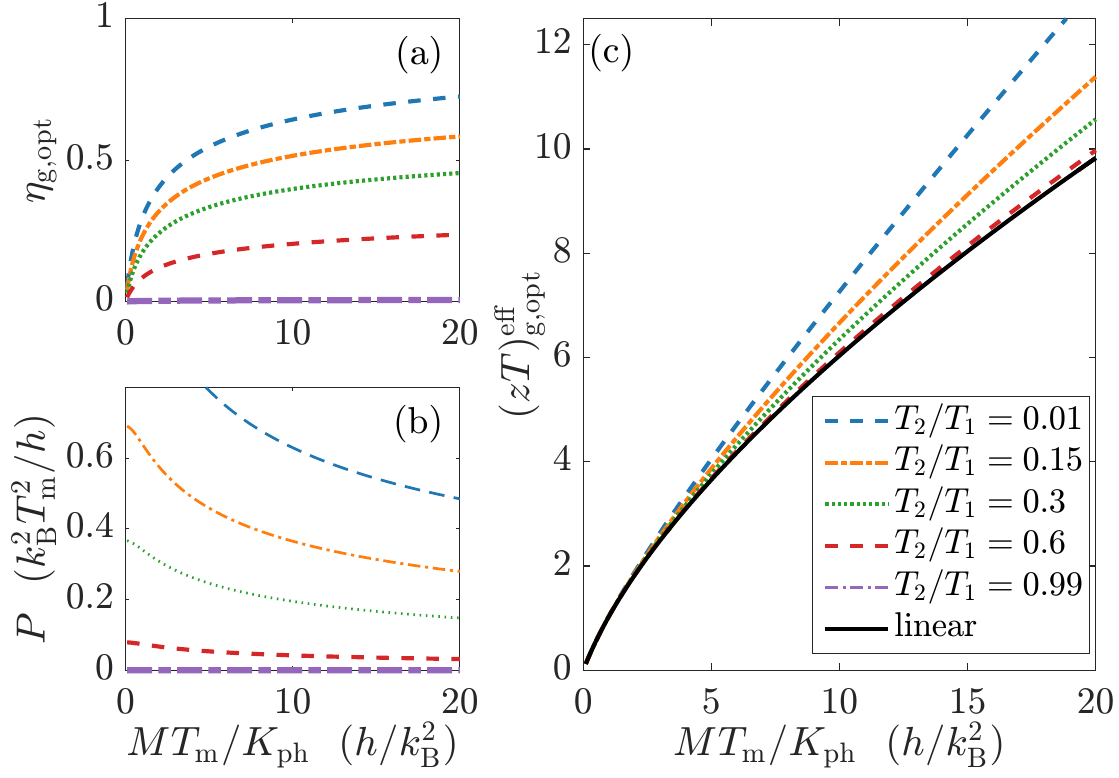}
  \caption{(a) Optimal efficiency $\eta_\text{g,opt}$, (b) output power $P$ at optimal efficiency, and (c) effective figure of merit $(zT)_\text{g,opt}^\text{eff}$ versus  $MT_\text{m}/K_\text{ph}$ for the thermoelectric generator under various $T_2/T_1$.}
  \label{fig:gen_etaPzT}
\end{figure}

Secondly, we calculate the corresponding optimal thermoelectric energy conversion efficiency $\eta_{\text{g,opt}}$ and demonstrate it in Fig.~\ref{fig:gen_etaPzT}(a). All lines of $\eta_{\text{g,opt}}$ start from the zero point, which can be attributed to the fact that the optimal output efficiency is zero when the phonon current $J$ is extremely large. As $MT_\text{m}/K_\text{ph}$ increases, $\eta_{\text{g,opt}}$ increases fast but it is lower than the Carnot efficiency [Eq.~\eqref{eq:Carnot}], because the system is irreversible. As $T_2/T_1$ decreases, the optimal efficiency increases remarkably. For $MT_\text{m}/K_\text{ph}=10 h/k_\text{B}^2$, the optimal efficiency is about 20\% when $T_2/T_1=0.6$; using the same $N/K_\text{ph}$ under $T_2/T_1=0.3$, the optimal efficiency increases to 38\%, for which the enhancement is approximately 2 times. Noting that the enhancement of Carnot efficiency due to the decrease of $T_2/T_1$ from 0.6 to 0.3 is 1.75 times, we can attribute most of the enhancement in efficiency to the increase of Carnot efficiency.

Finally, we show the output power $P$ in Fig. \ref{fig:gen_etaPzT}(b). Although the optimal efficiency is zero when $MT_\text{m}/K_\text{ph}$ is zero, the output power is not zero. When $MT_\text{m}/K_\text{ph}$ increases, the output power at optimal efficiency keeps decreasing. This observation is consistent with the finding that the output power at optimal efficiency is zero when phonon heat conduction is neglected~\cite{Whitney2014}. Most importantly, for a finite $K_\mathrm{ph}$, the output power $P$ at optimal efficiency is not zero.

To better compare the energy conversion efficiencies under linear and nonlinear regimes, let us recall the definition of $zT$.
In the linear transport regime, the best efficiency $\eta$ of a thermoelectric generator and the thermoelectric figure of merit $zT$ have the following relation \cite{Goldsmid2010, Snyder2008}:
\begin{equation}
\eta=\frac{T_1-T_2}{T_1}\frac{\mathcal{M}-1}{\mathcal{M}+T_2/T_1},\label{eq:gen_eta_zT}
\end{equation}
where $\mathcal{M}=\sqrt{zT_\text{m}+1}$.
Efficiencies under different $T_2/T_1$ can thus be calculated and compared by $zT$. To make direction comparison, we can define an effective figure of merit $(zT)_\text{g}^\text{eff}$ for nonlinear cases by solving Eq.~\eqref{eq:gen_eta_zT} for $zT$ as
\begin{equation}
(zT)_\text{g}^\text{eff}=\left[\frac{T_1-(1-\eta_\mathrm{g})T_2)}{(1-\eta_\mathrm{g})T_1-T_2}\right]^2-1.
\end{equation}
Derived from the efficiency, $(zT)_\text{g}^\text{eff}$ is just a mathematical quantity for a better comparison with the linear-case $zT$.
The calculated optimal effective figure of merit $(zT)_\text{g;opt}^\text{eff}$ is shown in Fig. \ref{fig:gen_etaPzT}(c). The effective $zT$ increases as $T_2/T_1$ decreases. This variation clearly demonstrates the enhancement of thermoelectric efficiency in the nonlinear transport regime. It was reported that $zT$  encapsulated the salient physics related to efficiency even in single-molecular junctions for $T_1=300$, $T_2=250$~K ($T_2/T_1=0.83$)  \cite{Bergfield_ACSNano2010}. Although the predictive power of $zT$ may lost when nonlinear effects kick in \cite{JPCM2013}, the optimal effective figure of merit is still reasonable for a thermoelectric generator. As shown in Fig. \ref{fig:gen_etaPzT}(c), the linear-transport $zT$ well captures the basic features of the nonlinear optimal efficiency described by $(zT)_\text{g;opt}^\text{eff}$ for $T_2/T_1 \ge 0.3$. And it demonstrates concisely that the effective $zT$ and thus thermoelectric conversion efficiency in the nonlinear regime is generally higher than that of the linear case.

\begin{figure}[tbp]
  \includegraphics[width=\linewidth]{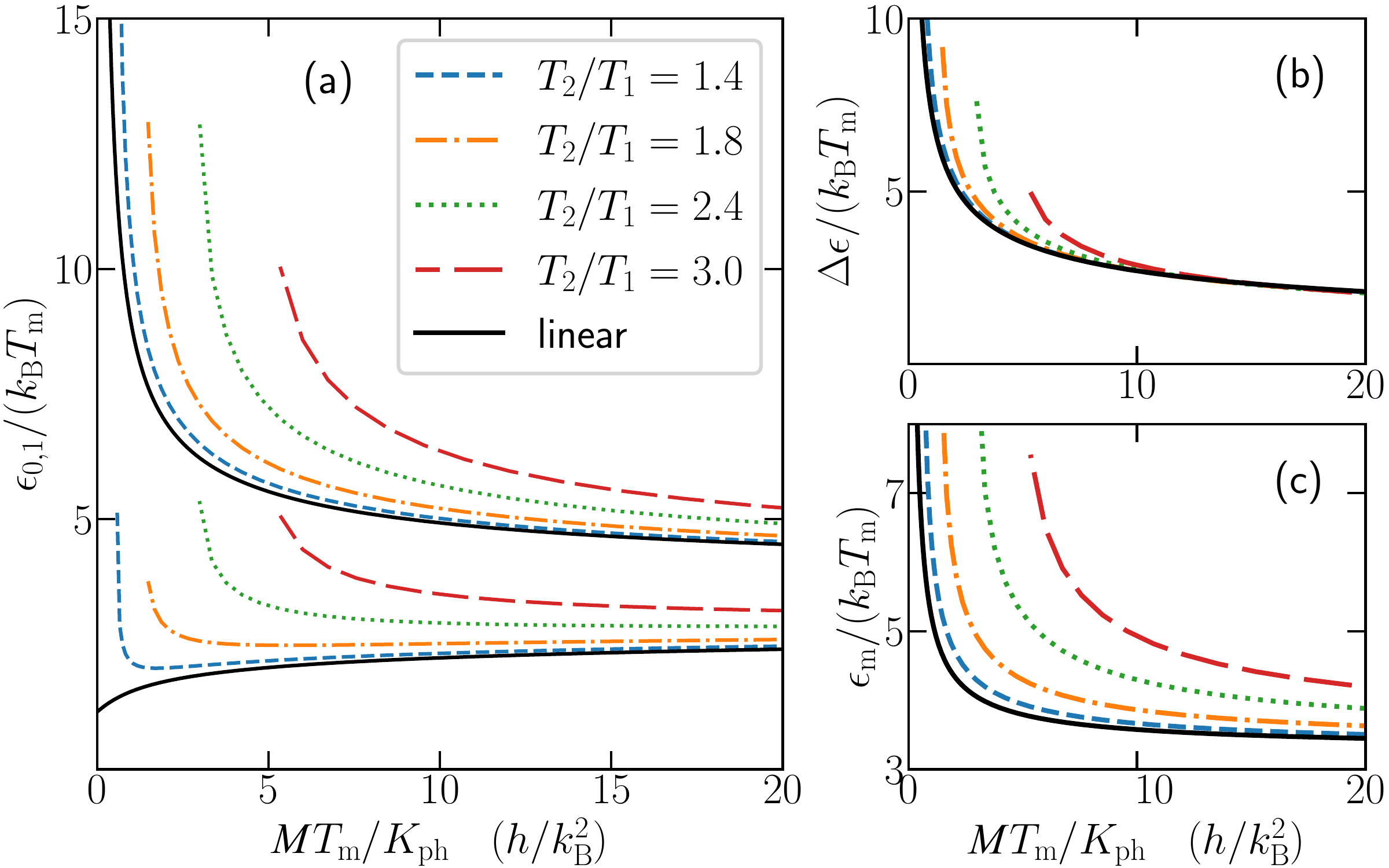}
  \caption{(a) Optimal transport window $[\epsilon_1, \epsilon_0]$, where $\epsilon_1<\epsilon_0$, (b) the width
  $\Delta\epsilon=\epsilon_0-\epsilon_1$, and (c) the center $\epsilon_\text{m}$ of the optimal transport window versus $MT_\text{m}/K_\text{ph}$, under different $T_2/T_1$ for the considered heat pump.}
  \label{fig:pump_e0e1}
\end{figure}

\subsection{Heat Pump}

In this subsection, we present results for a heat pump briefly. The optimal transport window for a heat pump with $M$ electronic transport channels and phonon heat conductance $K_{\text{ph}}$ [Fig.~\ref{fig:circuit}(b) with $T_2>T_1$] is shown in Fig. \ref{fig:pump_e0e1}. The positions of the optimal boxcar function, $\epsilon_0$ and $\epsilon_1$ ($\epsilon_1<\epsilon_0$), as a function of $MT_\text{m}/K_\text{ph}$ are depicted in Fig.~\ref{fig:pump_e0e1}(a). It is shown that $\epsilon_0$ and $\epsilon_1$ also deviate from the linear results. As $T_2/T_1$ increases, which implies that the temperature difference increases and nonlinear effects emerge, the deviation of $\epsilon_0$ and $\epsilon_1$ from the linear counterparts gets more and more significant. Unlike the case of a thermoelectric  where $\epsilon_0$ varies little with $T_2/T_1$, both $\epsilon_0$ and $\epsilon_1$ change significantly with $T_2/T_1$ and move away from 0 (the average chemical potential $\mu_\text{m}$) as $T_2/T_1$ increases in the nonlinear case. $\epsilon_0$ decreases as $MT_\text{m}/K_\text{ph}$ increases, resembling the linear case. By contrast, $\epsilon_1$ has different variation with $MT_\text{m}/K_\text{ph}$ for the nonlinear case.

The corresponding width of the optimal transport window $\Delta\epsilon=\epsilon_0-\epsilon_1$ is shown in Fig. \ref{fig:pump_e0e1}(b). When $T_2/T_1$ increases, $\Delta\epsilon$ generally increases. In addition, $\Delta\epsilon$ decreases when $MT_\text{m}/K_\text{ph}$ increases, and is very close to the linear case when $MT_\text{m}/K_\text{ph}$ is rather large ($>10 h/k_\text{B}^2$). This result differ from that of a thermoelectric generator and it means that the nonlinear effect is negligible in heat pumps with small phonon conduction. The center of the optimal transport window $\epsilon_\text{m}=(\epsilon_1+\epsilon_0)/2$ is shown in Fig.~\ref{fig:pump_e0e1}(c). $\epsilon_\text{m}$  increases as $T_2/T_1$ increases, \textit{i.e.} the optimal transport window goes away from $\mu_\text{m}$ when $T_2/T_1$ increases.

\begin{figure}[tbp]
  \includegraphics[width=0.7\linewidth]{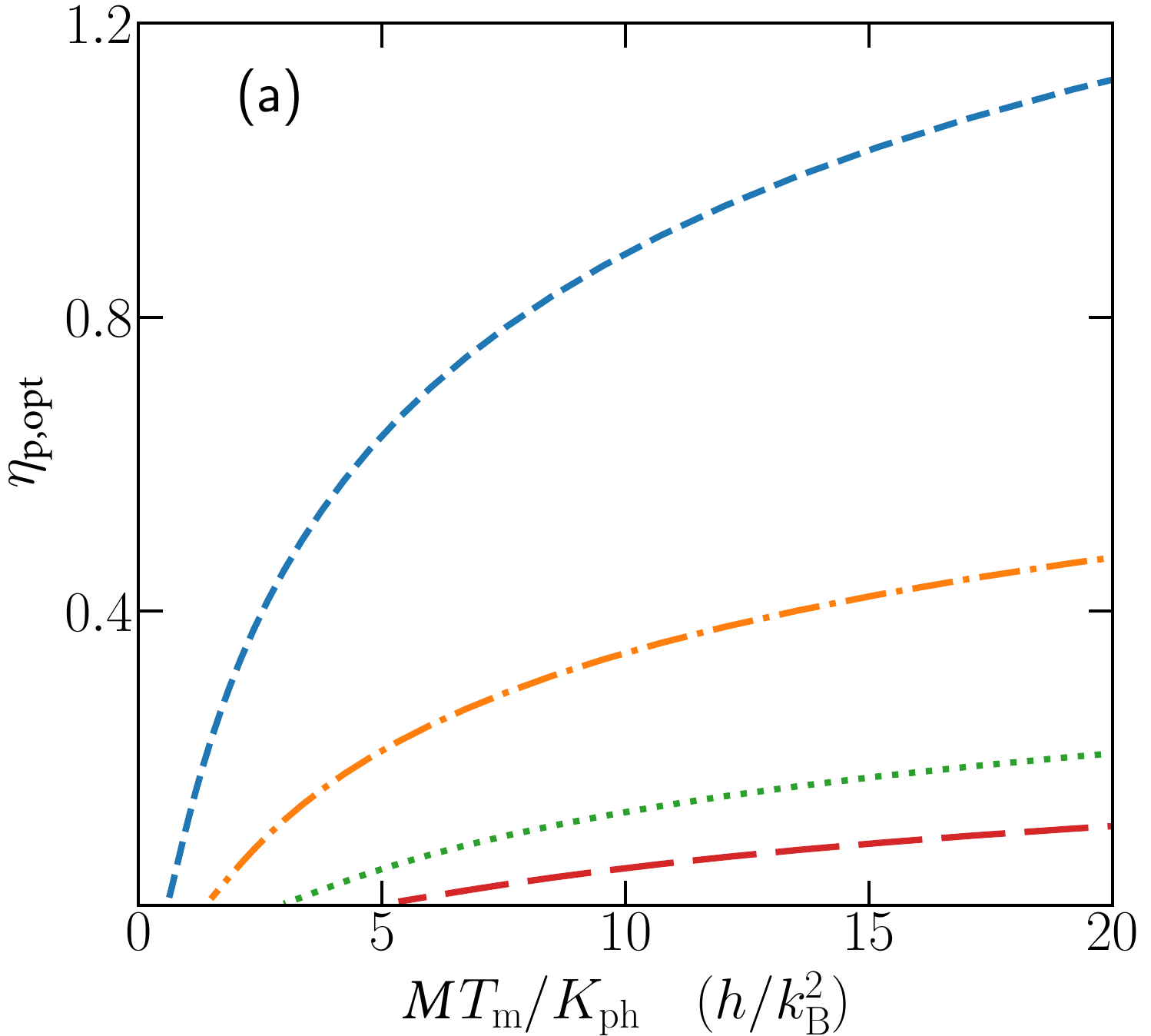}
  \caption{The optimal efficiency of the heat pump as a function of $MT_\text{m}/K_\text{ph}$ under various $T_2/T_1$. Color rendering is the same with that of Fig.~\ref{fig:pump_e0e1}.
  }
  \label{fig:pump_eta_zT}
\end{figure}

\begin{figure}[tbp]
  \includegraphics[width=0.7\linewidth]{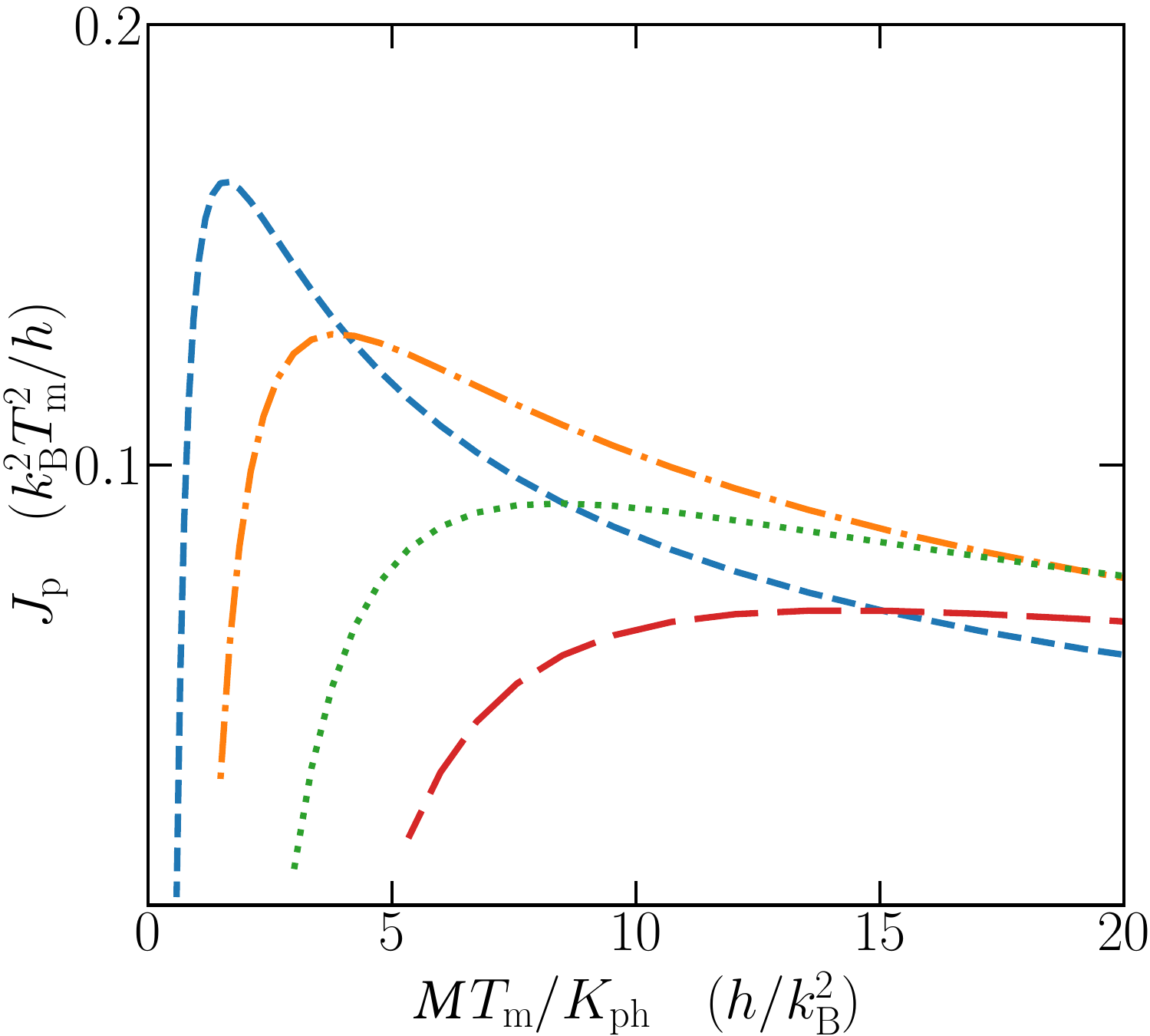}
  \caption{Pumped heat at optimal efficiency $J_\text{p}$ under different $T_2/T_1$. Color rendering is the same with that of Fig.~\ref{fig:pump_e0e1}.}
  \label{fig:pump_JU}
\end{figure}
The optimal energy conversion efficiency $\eta_\text{p,opt}$, as shown in Fig.~\ref{fig:pump_eta_zT}, increases as $MT_\text{m}/K_\text{ph}$ increases. It is reasonable because the process gets closer to a reversible process when $K_\mathrm{ph}$ gets smaller.  In the linear regime, the best efficiency for a heat pump is \cite{Goldsmid2010}
\begin{align}
\eta_\text{p}=\frac{\mathcal{M}T_1-T_2}{(T_2-T_1)(\mathcal{M}+1)}
\end{align}
with the same definition of $\mathcal{M}$ as in Eq.~\eqref{eq:gen_eta_zT}. Thus, the efficiency for a heat pump when $T_1=T_2$ is the best ($+\infty$) in the linear regime. As $T_2/T_1$ increases, $\eta_\text{p,opt}$ decreases because it is harder to take heat from the colder reservoir to the hotter reservoir when the temperature difference gets larger. This variation is distinctively different from thermoelectric generators. These results demonstrate that entering the nonlinear regime greatly hinders the energy conversion efficiency for a heat pump.

Figure~\ref{fig:pump_JU}(a) is the net pumped heat $J_\text{p}$ when the optimal efficiency is achieved, calculated using Eq.~\eqref{eq:Jp}. Under a nonzero $K_\text{ph}$,  $J_\text{p}$ at best efficiency is also nonzero, so it is also meaningful to pursue optimal efficiency in the heat pump. $J_\text{p}$ has a maximum when $MT_\text{m}/K_\text{ph}$ increases. The appearance of a maxium can be explained as follows: As $K_\text{ph}$ decreases, pumping heat from the colder reservoir to the hotter one is easier, so $J_\text{p}$ will increase first; when $K_\text{ph}$ goes to zero, the pumping at best efficiency gets closer to reversible progress, so $J_\text{p}$ decreases eventually. The peak of $J_\text{p}$ decreases as $T_2/T_1$ increases. Again, it's because the larger temperature difference obstructs pumping from the colder reservoir to the hotter reservoir.  Therefore, entering the nonlinear transport regime hinders the efficiency of a heat pump.

\section{Conclusion}\label{sec:conclusion}

We proposed a concise way to optimize the transmission function for the best thermoelectric energy conversion efficiency of a thermoelectric generator or a heat pump with $M$ electronic transport channels under the nonlinear transport regime. It is found that the optimal electronic transmission function for the best thermoelectric efficiency under nonzero phonon heat current is boxcar-shaped, and the corresponding output power is nonzero. The positions of the optimal electronic transmission function are also obtained. It is also shown that the maximum value of the thermoelectric efficiency of a thermoelectric generator can be significantly enhanced within the nonlinear transport regime.
By contrast, the efficiency of a heat pump is greatly reduced within the nonlinear regime.

Although we focus on the optimization for the best thermoelectric efficiency in this work, we would like to point out that the optimal strategy for finding the best thermoelectrics is to reach a compromise between high efficiency and high power output.

\begin{acknowledgments}

This work was supported by the Basic Science Center Project of NSFC (Grant No. 52388201),  the National Natural Science Foundation of China (Grant Nos. 12574256), the Shenzhen Science and Technology Program (Grant Nos. RCYX20221008092848063), the Beijing Advanced Innovation Center for Future Chip (ICFC), the Beijing Advanced Innovation Center for Materials Genome Engineering, the Quantum Science and Technology-National Science and Technology Major Project (Grant no. 2023ZD0300500), and the Fundamental and Interdisciplinary Disciplines Breakthrough Plan of the Ministry of Education of China (Grant no. JYB2025XDXM408).

\end{acknowledgments}

\textit{Data availability} The data that support the findings of this article are not publicly available. The data are available from the authors upon reasonable request.

\newpage
\appendix
\renewcommand\thefigure{\thesection.\arabic{figure}}

\section{Optimization of thermoelectric heat pumps}

With Eq.~\eqref{eq:delta_current}, we have
\begin{equation}
  \delta\eta_\mathrm{p}{\approx}\left(\frac{{\delta}J_e}{UI}-\frac{J}{UI^2}{\delta}I\right)
  =\frac{1}{hUI^2}\int_{-\infty}^{\infty}g_\mathrm{p}(\epsilon)\delta\mathcal{T}(\epsilon)\,\mathrm{d}\epsilon,
\end{equation}
where
\begin{equation}
g_\mathrm{p}(\epsilon)\equiv[f_1(\epsilon)-f_2(\epsilon)][I(\epsilon-\mu_1)-Je].
\end{equation}

Notice that $g_\mathrm{p}(\epsilon)$ has two zero points, which are
\begin{subequations}
\begin{align}
\epsilon_0&=\mu_1-eU/(1-T_2/T_1),\\
\epsilon_1&=\mu_1+eJ/I.
\end{align}\label{eq:pump_zero_points}
\end{subequations}

The positions of $\epsilon_0$ and $\epsilon_1$ are similar to the ones of a thermoelectric generator [Eq.~\eqref{eq:zero_points}], but $T_2>T_1$ in this case of a heat pump. According to the second law of thermodynamics, heat pumps satisfy $\eta_\mathrm{p}\le1/(T_2/T_1-1)$ \cite{Ewing1910}, so in this case $\epsilon_1\le\epsilon_0$. Thus, we can write
$$
g_\mathrm{p}(\epsilon)\begin{cases}
  \ge 0,&\text{ if } \epsilon_1 \le \epsilon \le \epsilon_0,\\
  <0,&\text{ elsewhere.}
\end{cases}
$$
Consequently, the optimal transmission function should be in the following form:
\begin{equation}
\mathcal{T}(\epsilon)=\begin{cases}
  M, &\text{ if } \epsilon_1 \le \epsilon \le \epsilon_0,\\
  0, &\text{ elsewhere.}
\end{cases}\label{eq:pump_opt_transmission}
\end{equation}

The optimal transmission function for a heat pump with $M$ electronic transport channels is also a boxcar function, which agrees well with the results in the nonlinear regime without phonon conduction~\cite{Whitney2014,Whitney2015}.

The thermoelectric efficiency of the heat pump varies with the voltage $U$ in the circuit. Therefore, the best voltage for the highest energy conversion efficiency can also be acquired by optimizing the voltage $U$:
\begin{align}    \partial_{U}\eta_\mathrm{p}=0. \label{eq:eta}
\end{align}
With the optimal transmission function [Eq.~\eqref{eq:pump_opt_transmission}],  Eqs.~\eqref{eq:pump_zero_points} and ~\eqref{eq:eta} become
\begin{subequations}
\begin{align}
  \epsilon_0&=\mu_1-eU/(1-T_2/T_1),\\
  \epsilon_1&=\mu_1+eJ(\epsilon_1, \epsilon_0)/I(\epsilon_1, \epsilon_0),\\
  \begin{split}
    hJ(\epsilon_1, \epsilon_0)&+\frac{(\mu_1-eU)M}{k_\text{B}T_2}\times\\
    \int_{\epsilon_1}^{\epsilon_0}f_2(\epsilon)&[1-f_2(\epsilon)](\epsilon-\epsilon_1)\,\mathrm{d}\epsilon=0,
  \end{split}
\end{align}\label{eq:pump}
\end{subequations}
where
\begin{equation}\label{eq:JpApp}
  J(\epsilon_1,\epsilon_0)=\frac{M}{h}\int_{\epsilon_1}^{\epsilon_0}[f_1(\epsilon)-f_2(\epsilon)](\epsilon-\mu_1)\mathrm{d}\epsilon+(T_1-T_2)K_\text{ph}.
\end{equation}
By solving Eqs.~\eqref{eq:pump}, we can determine $\epsilon_0$, $\epsilon_1$, $U$, and thus the optimal transmission function and optimal efficiency for the heat pump.
This derivation can also be extended to systems with non-constant density of modes, $M=M(x)$.

The closed-form solution is:
\begin{subequations}
\begin{align}
  \epsilon_0&=\mu_1-eU/(1-T_2/T_1),\\
  \begin{split}
   {\epsilon_1} &= {\mu _1} + \frac{{e{K_{ph}}\left( {{T_1} - {T_2}} \right) + \frac{{eM}}{h}\left[ {{G_1} - {G_2} - \left( {{\mu _2} - {\mu _1}} \right){F_2}} \right]}}{{\frac{{eM}}{h}({F_1} - {F_2})}}
  \end{split}\\
  \begin{split}
0 &= h{K_{ph}}\left( {{T_1} - {T_2}} \right) + M\left( {{G_1} - {G_2} + {\mu _1}{F_2}} \right)\\
& - {f_2}({\epsilon_0})M\left( {{\mu _1} - eU} \right)\left( {{\epsilon_0} - {\epsilon_1}} \right).
 \end{split}
\end{align}
\end{subequations}
where $G_n=G_n(\epsilon_1,\epsilon_0)$, and $F_n=F_n(\epsilon_1,\epsilon_0)$.

\section{The best transmission function in the linear regime}

As stated in the introduction, the optimal transmission function for the best thermoelectric efficiency in the linear regime is also boxcar-shaped. For a system with maximum $M$ electronic transport channels, the positions $\epsilon_0$ and $\epsilon_1$ are determined according to the method described in Ref.~\onlinecite{DingSifan2023}. In this appendix, we briefly summarize the results for $\epsilon_0$ and $\epsilon_1$ in the linear response regime. $\epsilon_0$ and $\epsilon_1$ can be determined by solving the following equations~\cite{DingSifan2023}:
\begin{align}\label{eq:appx0x1linear}
\left\{ \begin{array}{cl}
{x _0} + {x_1} &= 2\frac{{{I_2}({x _0},{x_1}) + \beta }}{{{I_1}({x _0},{x_1})}}\\
{x_0}{x _1} &= \frac{{{I_2}({x _0},{x _1}) + \beta }}{{{I_0}({x _0},{x _1})}}
\end{array} \right. ,
\end{align}
where $x_0$ and $x_1$ are defined as
\begin{align}\label{eq:appx0}
    x_0&=(\epsilon_0-\mu)/k_BT,\\\label{eq:appx1}
    x_1&=(\epsilon_1-\mu)/k_BT,
\end{align}
$I_n(x_0,x_1) (n=0,1,2)$ is defined as
\begin{equation}\label{eq:appIn}
  I_n(x_0,x_1)\equiv M\int_{x_0}^{x_1}x^n\frac{\mathrm{e}^{x}}{\left(\mathrm{e}^{x}+1\right)^{2}}\mathrm{d}x,
\end{equation}
and $\beta$ is a dimensionless quantity representing the phonon conduction:
\begin{equation}
 \beta= \frac{h}{k_\text{B}^2T}K_{\text{ph}}.
\end{equation}
Here, $K_{\text{ph}}$ is the thermal conductance contributed by lattice vibrations~\cite{cxb_small2018}:
\begin{equation}
  K_{\text{ph}}=\frac{k_\text{B}^2T}{h} \int_{0}^{+\infty} \mathrm{d}x\,\frac{x^2\mathrm{e}^x}{(\mathrm{e}^x-1)^2}\mathcal{T}_{\text{ph}}(x),
\end{equation}
with $\mathcal{T}_{\text{ph}}(x)$ the phonon transmission function.

\section{Eq.~\eqref{eq:gen} in the $J_{ph}\to +\infty$ limit}

In the section, we check Eq.~\eqref{eq:gen} in the limit of extremely large phonon conduction.

Firstly, as phonon conduction approaches infinity, we have $J_{\text{ph}} \gg I/e$ and thus the total heat current $J \gg I/e$. As a result, the optimal position $\epsilon_1 \gg 1$ according to Eq.~(\ref{eq:gen}b), and all the integrals over [$\epsilon_0$, $\epsilon_1$] can be replaced by over [$\epsilon_0$, $+\infty$]. Secondly, finite terms in Eq.~\eqref{eq:gen} can be neglected as $\epsilon_1 \gg \mu_1$ and $eJ/I \gg \mu_1$. Then, Eqs.~(\ref{eq:gen}b-c) reduce to the following expressions:
\begin{align}
        {\epsilon_1} &= eJ({\epsilon_0}, + \infty )/I({\epsilon_0}, + \infty ),\label{eq:app21bP} \\
    0&=hJ({\epsilon_0}, + \infty ) + \frac{{eUM}}{{{k_{\rm{B}}}{T_2}}} \times ( - {\epsilon_1})\smallint_{{\epsilon_0}}^{ + \infty } {{f_2}} (\epsilon)[1 - {f_2}(\epsilon)] {\rm{d}\epsilon}. \label{eq:app21cP}
\end{align}
Further considering that ${f_2}'(\epsilon) =   - \frac{1}{{{k_B}{T_2}}}{f_2}(\epsilon)[1 - {f_2}(\epsilon)]$, where $f' (\epsilon)$ is the derivative of $f$ with respect to $\epsilon$, we have
\begin{align}
\int_{{\epsilon_0}}^{ + \infty }  {{f_2}} (\epsilon)[1 - {f_2}(\epsilon)] {\rm{d}\epsilon} &=  - {k_B}{T_2}\int_{{\epsilon_0}}^{ + \infty } {{f_2}'} (\epsilon){\rm{d}\epsilon} \cr
&= {k_B}{T_2}{f_2}\left( {{\epsilon_0}} \right).
\end{align}
Thus, Eq.~\eqref{eq:app21cP} can be further reduced to
\begin{align}
hJ({\epsilon_0}, + \infty ) + \frac{{eUM}}{{{k_{\rm{B}}}{T_2}}} \times ( - {\epsilon_1}){k_B}{T_2}{f_2}\left( {{\epsilon_0}} \right) = 0.
\end{align}
Combine this equation with Eq.~\eqref{eq:app21bP}  eliminate $J$ and with Eq.~(\ref{eq:gen}a) to eliminate $eU$, then we have
\begin{align}\label{eq:app21cPP}
0 = \frac{h}{e}I({\epsilon_0}, + \infty ) - \left( {{\epsilon_0} - {\mu _1}} \right)\left( {1 - \frac{{{T_2}}}{{{T_1}}}} \right)M{f_2}\left( {{\epsilon_0}} \right) .
\end{align}

Applying the closed-form solution of $I$ (Eq.~\eqref{eq:I_closedForm}), we have
\begin{align}\label{eq:appI0infty}
I({\epsilon_0}, + \infty ) &= \frac{{Me{k_B}}}{h}\left[ {T_1}\ln \left( {1 + {e^{ - \frac{{{\epsilon_0} - {\mu _1}}}{{{k_B}{T_1}}}}}} \right) \right. \cr
&\left. - {T_2}\ln \left( {1 + {e^{ - \frac{{{\epsilon_0} - {\mu _2}}}{{{k_B}{T_2}}}}}} \right) \right].
\end{align}
In addition, we can replace $eU$ by $\mu_2-\mu_1$ in Eq.~(\ref{eq:gen}a) to get:
\begin{align}\label{eq:appx02x01x0m}
\frac{{{\epsilon_0} - {\mu _2}}}{{{k_B}{T_2}}} = \frac{{{\epsilon_0} - {\mu _1}}}{{{k_B}{T_1}}} =\frac{{{\epsilon_0} - {\mu _m}}}{{{k_B}{T_m}}},
\end{align}
which means
\begin{align}\label{app:eq:f1x0=f2x0}
f_1(x_0)=f_2(x_0)
\end{align}
and
\begin{align}\label{eq:appI0infty_simple}
I({\epsilon_0}, + \infty ) = \frac{{Me{k_B}}}{h} ({T_1}-{T_2}) \ln \left( {1 + {e^{ - \frac{{{\epsilon_0} - {\mu _1}}}{{{k_B}{T_1}}}}}} \right).
\end{align}
Finally, substitute the above equation into Eq.~\eqref{eq:app21cPP} and adopt Eq.~\eqref{app:eq:f1x0=f2x0}, then we obtain
\begin{align}
0& = \ln \left( {1 + {e^{ - \frac{{{\epsilon_0} - {\mu _1}}}{{{k_B}{T_1}}}}}} \right) - \frac{{{\epsilon_0} - {\mu _1}}}{{{k_B}{T_1}}}{f_1}\left( {{\epsilon_0}} \right)\cr
&=\ln \left( {1 + {e^{ - {x_0}}}} \right) - \frac{{{x_0}}}{{{e^{{x_0}}} + 1}}.
\end{align}
This equation is the equation for $\epsilon_0$ in the $J_{\text{ph}}\to +\infty$ limit. Its numerical solution is
\begin{align}
    {x_0} = \frac{{{\epsilon_0} - {\mu _1}}}{{{k_B}{T_1}}} \approx 1.145.
\end{align}
Considering Eq.~\eqref{eq:appx02x01x0m}, we have
\begin{align}
{\epsilon_0} &\approx {\mu _\alpha} + 1.145{k_B}{T_\alpha},
\end{align}
with $\alpha=1,2,\text{m}$.

\section{Eq.~\eqref{eq:gen} in the linear regime}
    In this section, we check Eq.~\eqref{eq:gen} in the linear regime, where both the bias and temperature difference of the two reservoirs are very small. Let $T=(T_1+T_2)/2$, then we have
    \begin{align} \label{eq:appDT}
     T_1&\approx T_2\approx T, \,    \Delta T \ll T,\\
        \Delta \mu &\ll k_BT.
    \end{align}

(1) For Eq.~(\ref{eq:gen}a), we can get
\begin{align}\label{eq:appx0-mu1}
{\epsilon_0} - {\mu _1} = \frac{{eU{T_1}}}{{{T_1} - {T_2}}} \approx  - T\frac{{\Delta \mu }}{{\Delta T}}
\end{align}
based on Eq.~\eqref{eq:appDT} and Eq.~\eqref{eq:U}. For brevity, we introduce a dimensionless quantity $x_0$ [Eq.~(\ref{eq:appx0})] to replace $\epsilon_0$, then, Eq.~\eqref{eq:appx0-mu1} becomes
\begin{align}\label{eq:app21alinear}
{x_0} \approx  - \frac{{\Delta \mu }}{{{k_B}\Delta T}}.
\end{align}

(2)For Eq.~(\ref{eq:gen}b), we can firstly expand the Fermi-Dirac distribution functions to the linear order of $\Delta \mu$ and $\Delta T$ under the linear regime:
\begin{align}
&{f_1}\left( E \right) - {f_2}\left( E \right) \cr
&\approx \frac{{\partial f}}{{\partial \mu }}\Delta \mu + \frac{{\partial f}}{{\partial T}}\Delta T\cr
& =  - \frac{{df}}{{dx}}\left( {\frac{{\Delta \mu }}{{{k_B}T}} + x\frac{{\Delta T}}{T}} \right),
\end{align}
where $x\equiv(\epsilon-\mu)/k_bT$. Consequently, we can express the current in the linear form:
\begin{align}
    I(\epsilon_0,{\epsilon_1}) &= \frac{{eM}}{h}\mathop \int \nolimits_{{\epsilon_0}}^{{\epsilon_1}} [{f_1}(\epsilon) - {f_2}(\epsilon)]d\epsilon\cr
 &= \frac{e}{h}\left( {{I_0}\Delta \mu  + {k_B}{I_1}\Delta T} \right),
\end{align}
where the definition of $I_n$ is the same with Eqs~.(\ref{eq:appx0}-\ref{eq:appIn}).

Similarly, the heat current can be reduced to
\begin{align}\label{eq:appJlinear}
  J({\epsilon_0},{\epsilon_1}) = {I_1} \frac{{{k_B}T}}{h}\Delta \mu  + ({I_2} + \beta )\frac{{k_B^2T}}{h}\Delta T.
\end{align}

With these reduced expressions of $I$ and $J$, Equation~(\ref{eq:gen}b) can be written as:
\begin{align}
  {x_1} = \frac{{{\epsilon_1} - {\mu _1}}}{{{k_B}T}} = \frac{{{I_1} \cdot \Delta \mu  + ({I_2} + \beta )k_B^{}\Delta T}}{{{I_0}\Delta \mu  + {k_B}{I_1}\Delta T}}.
\end{align}
Substituting Eq.~\eqref{eq:app21alinear} into the above equation to get rid of $\Delta \mu/\Delta T$, we have
\begin{align}\label{eq:app21blinear}
{x_1} = \frac{{ - {I_1} \cdot {x_0} + ({I_2} + \beta )}}{{ - {I_0}{x_0} + {I_1}}}.
\end{align}

(3) For Eq.~(\ref{eq:gen}c), noting that
\begin{align}
{f_2}(\epsilon)[1 - {f_2}(\epsilon)] &=  - \frac{1}{{{k_B}T}}\left( { - \frac{{df}}{{dx}}} \right)\\
\frac{{\epsilon - {\epsilon_1}}}{{{k_B}T}}& = \frac{{ \epsilon- \mu }}{{{k_B}T}} + \frac{{\mu  - {\epsilon_1}}}{{{k_B}T}} = x - {x_1},
\end{align}
we have
\begin{align}\label{eq:app21c2}
&\frac{{eUM}}{{{k_B}{T_2}}}\int\limits_{{_0}}^{{\epsilon_1}} {{f_2}(\epsilon)[1 - {f_2}(\epsilon)]\left( { \epsilon- {\epsilon_1}} \right)d\epsilon} \cr
 &\approx \frac{{eUM}}{{{k_B}T}}\int\limits_{{\epsilon_0}}^{{\epsilon_1}} {\left( { - \frac{{df}}{{dx}}} \right)\left( { \epsilon- {\epsilon_1}} \right)d\epsilon} \cr
 &= eU{k_B}TM\int\limits_{{x_0}}^{{x_1}} {\left( { - \frac{{df}}{{dx}}} \right)\left( {x - {x_1}} \right)dx} \cr
 &=  - \Delta \mu  \cdot {k_B}T \cdot \left( {{I_1} - {x_1}{I_0}} \right).
\end{align}
Combining Eq.~\eqref{eq:app21c2} with the linear expansion of $J$ [Eq.~\eqref{eq:appJlinear}], we get
\begin{align}\label{eq:app21clinear}
{x_1} =  - \frac{{\left( {{I_2} + \beta } \right)k_B^{}\Delta T}}{{{I_0}\Delta \mu }}.
\end{align}

Multiplying Eq.~\eqref{eq:app21alinear} with Eq.~\eqref{eq:app21clinear}, we obtain
\begin{align}\label{eq:appx0x1}
{x_0}{x_1} = \frac{{{I_2} + \beta }}{{{I_0}}}.
\end{align}

Further, from Eq.~\eqref{eq:app21blinear}, we have
\[{x_1}\left( { - {I_0}{x_0} + {I_1}} \right) =  - {I_1} \cdot {x_0} + ({I_2} + \beta )\]
Substitute Eq.~\eqref{eq:appx0x1} to eliminate $x_0x_1$ in the left-hand side of the above equation, then we get
\begin{align}\label{eq:appx0+x1}
{x_1} + {x_0} = \frac{{2({I_2} + \beta )}}{{{I_1}}}.
\end{align}
Equations (\ref{eq:appx0x1}-\ref{eq:appx0+x1}) are the exactly the optimization equations [Eq.~\eqref{eq:appx0x1linear}] under the linear regime. In this way, we confirm that Eq.~\eqref{eq:gen} reduces to Eq.~\eqref{eq:appx0x1linear} in the linear regime. In Eq.~\eqref{eq:appx0x1linear}, both $\Delta T$ and  $\Delta \mu$ are absent, which is consistent with the assumption of being in the linear regime.


\begin{thebibliography}{56}%
\makeatletter
\providecommand \@ifxundefined [1]{%
 \@ifx{#1\undefined}
}%
\providecommand \@ifnum [1]{%
 \ifnum #1\expandafter \@firstoftwo
 \else \expandafter \@secondoftwo
 \fi
}%
\providecommand \@ifx [1]{%
 \ifx #1\expandafter \@firstoftwo
 \else \expandafter \@secondoftwo
 \fi
}%
\providecommand \natexlab [1]{#1}%
\providecommand \enquote  [1]{``#1''}%
\providecommand \bibnamefont  [1]{#1}%
\providecommand \bibfnamefont [1]{#1}%
\providecommand \citenamefont [1]{#1}%
\providecommand \href@noop [0]{\@secondoftwo}%
\providecommand \href [0]{\begingroup \@sanitize@url \@href}%
\providecommand \@href[1]{\@@startlink{#1}\@@href}%
\providecommand \@@href[1]{\endgroup#1\@@endlink}%
\providecommand \@sanitize@url [0]{\catcode `\\12\catcode `\$12\catcode
  `\&12\catcode `\#12\catcode `\^12\catcode `\_12\catcode `\%12\relax}%
\providecommand \@@startlink[1]{}%
\providecommand \@@endlink[0]{}%
\providecommand \url  [0]{\begingroup\@sanitize@url \@url }%
\providecommand \@url [1]{\endgroup\@href {#1}{\urlprefix }}%
\providecommand \urlprefix  [0]{URL }%
\providecommand \Eprint [0]{\href }%
\providecommand \doibase [0]{https://doi.org/}%
\providecommand \selectlanguage [0]{\@gobble}%
\providecommand \bibinfo  [0]{\@secondoftwo}%
\providecommand \bibfield  [0]{\@secondoftwo}%
\providecommand \translation [1]{[#1]}%
\providecommand \BibitemOpen [0]{}%
\providecommand \bibitemStop [0]{}%
\providecommand \bibitemNoStop [0]{.\EOS\space}%
\providecommand \EOS [0]{\spacefactor3000\relax}%
\providecommand \BibitemShut  [1]{\csname bibitem#1\endcsname}%
\let\auto@bib@innerbib\@empty
\bibitem [{\citenamefont {Vining}(2009)}]{Vining_NatMater2009}%
  \BibitemOpen
  \bibfield  {author} {\bibinfo {author} {\bibfnamefont {C.~B.}\ \bibnamefont
  {Vining}},\ }\bibfield  {title} {\bibinfo {title} {An inconvenient truth
  about thermoelectrics},\ }\href {http://dx.doi.org/10.1038/nmat2361}
  {\bibfield  {journal} {\bibinfo  {journal} {Nat. Mater.}\ }\textbf {\bibinfo
  {volume} {8}},\ \bibinfo {pages} {83} (\bibinfo {year} {2009})}\BibitemShut
  {NoStop}%
\bibitem [{\citenamefont {He}\ and\ \citenamefont {Tritt}(2017)}]{HeJ_Sci2017}%
  \BibitemOpen
  \bibfield  {author} {\bibinfo {author} {\bibfnamefont {J.}~\bibnamefont
  {He}}\ and\ \bibinfo {author} {\bibfnamefont {T.~M.}\ \bibnamefont {Tritt}},\
  }\bibfield  {title} {\bibinfo {title} {Advances in thermoelectric materials
  research: Looking back and moving forward},\ }\href
  {https://doi.org/doi:10.1126/science.aak9997} {\bibfield  {journal} {\bibinfo
   {journal} {Science}\ }\textbf {\bibinfo {volume} {357}},\ \bibinfo {pages}
  {eaak9997} (\bibinfo {year} {2017})}\BibitemShut {NoStop}%
\bibitem [{\citenamefont {Xu}\ \emph {et~al.}(2014)\citenamefont {Xu},
  \citenamefont {Gan},\ and\ \citenamefont {Zhang}}]{xuyong_PRL2014}%
  \BibitemOpen
  \bibfield  {author} {\bibinfo {author} {\bibfnamefont {Y.}~\bibnamefont
  {Xu}}, \bibinfo {author} {\bibfnamefont {Z.}~\bibnamefont {Gan}},\ and\
  \bibinfo {author} {\bibfnamefont {S.-C.}\ \bibnamefont {Zhang}},\ }\bibfield
  {title} {\bibinfo {title} {Enhanced thermoelectric performance and anomalous
  seebeck effects in topological insulators},\ }\href
  {https://doi.org/10.1103/PhysRevLett.112.226801} {\bibfield  {journal}
  {\bibinfo  {journal} {Phys. Rev. Lett.}\ }\textbf {\bibinfo {volume} {112}},\
  \bibinfo {pages} {226801} (\bibinfo {year} {2014})}\BibitemShut {NoStop}%
\bibitem [{\citenamefont {Zhao}\ \emph {et~al.}(2024)\citenamefont {Zhao},
  \citenamefont {Xue}, \citenamefont {Zhang}, \citenamefont {Zhi},
  \citenamefont {Ma}, \citenamefont {Qiu}, \citenamefont {Zhang}, \citenamefont
  {Ye}, \citenamefont {Mu}, \citenamefont {Cheng}, \citenamefont {Wang},
  \citenamefont {Hou}, \citenamefont {Zhao}, \citenamefont {Xie}, \citenamefont
  {Cao}, \citenamefont {Liu}, \citenamefont {Mao}, \citenamefont {Fu},
  \citenamefont {Wang},\ and\ \citenamefont {Zhang}}]{zhangqian_Nat2024}%
  \BibitemOpen
  \bibfield  {author} {\bibinfo {author} {\bibfnamefont {P.}~\bibnamefont
  {Zhao}}, \bibinfo {author} {\bibfnamefont {W.}~\bibnamefont {Xue}}, \bibinfo
  {author} {\bibfnamefont {Y.}~\bibnamefont {Zhang}}, \bibinfo {author}
  {\bibfnamefont {S.}~\bibnamefont {Zhi}}, \bibinfo {author} {\bibfnamefont
  {X.}~\bibnamefont {Ma}}, \bibinfo {author} {\bibfnamefont {J.}~\bibnamefont
  {Qiu}}, \bibinfo {author} {\bibfnamefont {T.}~\bibnamefont {Zhang}}, \bibinfo
  {author} {\bibfnamefont {S.}~\bibnamefont {Ye}}, \bibinfo {author}
  {\bibfnamefont {H.}~\bibnamefont {Mu}}, \bibinfo {author} {\bibfnamefont
  {J.}~\bibnamefont {Cheng}}, \bibinfo {author} {\bibfnamefont
  {X.}~\bibnamefont {Wang}}, \bibinfo {author} {\bibfnamefont {S.}~\bibnamefont
  {Hou}}, \bibinfo {author} {\bibfnamefont {L.}~\bibnamefont {Zhao}}, \bibinfo
  {author} {\bibfnamefont {G.}~\bibnamefont {Xie}}, \bibinfo {author}
  {\bibfnamefont {F.}~\bibnamefont {Cao}}, \bibinfo {author} {\bibfnamefont
  {X.}~\bibnamefont {Liu}}, \bibinfo {author} {\bibfnamefont {J.}~\bibnamefont
  {Mao}}, \bibinfo {author} {\bibfnamefont {Y.}~\bibnamefont {Fu}}, \bibinfo
  {author} {\bibfnamefont {Y.}~\bibnamefont {Wang}},\ and\ \bibinfo {author}
  {\bibfnamefont {Q.}~\bibnamefont {Zhang}},\ }\bibfield  {title} {\bibinfo
  {title} {Plasticity in single-crystalline mg3bi2 thermoelectric material},\
  }\href {https://doi.org/10.1038/s41586-024-07621-8} {\bibfield  {journal}
  {\bibinfo  {journal} {Nature}\ }\textbf {\bibinfo {volume} {631}},\ \bibinfo
  {pages} {777} (\bibinfo {year} {2024})}\BibitemShut {NoStop}%
\bibitem [{\citenamefont {Goldsmid}(2010)}]{Goldsmid2010}%
  \BibitemOpen
  \bibfield  {author} {\bibinfo {author} {\bibfnamefont {H.~J.}\ \bibnamefont
  {Goldsmid}},\ }\href {https://doi.org/10.1007/978-3-642-00716-3} {\emph
  {\bibinfo {title} {Introduction to Thermoelectricity}}},\ \bibinfo {series}
  {Springer {{Series}} in {{Materials Science}}}, Vol.\ \bibinfo {volume}
  {121}\ (\bibinfo  {publisher} {{Springer Berlin Heidelberg}},\ \bibinfo
  {address} {{Berlin, Heidelberg}},\ \bibinfo {year} {2010})\BibitemShut
  {NoStop}%
\bibitem [{\citenamefont {Benenti}\ \emph {et~al.}(2017)\citenamefont
  {Benenti}, \citenamefont {Casati}, \citenamefont {Saito},\ and\ \citenamefont
  {Whitney}}]{WhitneyPR2017}%
  \BibitemOpen
  \bibfield  {author} {\bibinfo {author} {\bibfnamefont {G.}~\bibnamefont
  {Benenti}}, \bibinfo {author} {\bibfnamefont {G.}~\bibnamefont {Casati}},
  \bibinfo {author} {\bibfnamefont {K.}~\bibnamefont {Saito}},\ and\ \bibinfo
  {author} {\bibfnamefont {R.~S.}\ \bibnamefont {Whitney}},\ }\bibfield
  {title} {\bibinfo {title} {Fundamental aspects of steady-state conversion of
  heat to work at the nanoscale},\ }\href@noop {} {\bibfield  {journal}
  {\bibinfo  {journal} {Phys. Rep.}\ }\textbf {\bibinfo {volume} {694}},\
  \bibinfo {pages} {1} (\bibinfo {year} {2017})}\BibitemShut {NoStop}%
\bibitem [{\citenamefont {Whitney}(2014)}]{Whitney2014}%
  \BibitemOpen
  \bibfield  {author} {\bibinfo {author} {\bibfnamefont {R.~S.}\ \bibnamefont
  {Whitney}},\ }\bibfield  {title} {{\bibinfo {title} {Most
  {Efficient} {Quantum} {Thermoelectric} at {Finite} {Power} {Output}}},\
  }\href {https://doi.org/10.1103/PhysRevLett.112.130601} {\bibfield  {journal}
  {\bibinfo  {journal} {Phys. Rev. Lett.}\ }\textbf {\bibinfo {volume} {112}},\
  \bibinfo {pages} {130601} (\bibinfo {year} {2014})}\BibitemShut {NoStop}%
\bibitem [{\citenamefont {Park}\ \emph {et~al.}(2025)\citenamefont {Park},
  \citenamefont {Ganose},\ and\ \citenamefont {Xia}}]{ParkAPR2025}%
  \BibitemOpen
  \bibfield  {author} {\bibinfo {author} {\bibfnamefont {J.}~\bibnamefont
  {Park}}, \bibinfo {author} {\bibfnamefont {A.~M.}\ \bibnamefont {Ganose}},\
  and\ \bibinfo {author} {\bibfnamefont {Y.}~\bibnamefont {Xia}},\ }\bibfield
  {title} {\bibinfo {title} {Advances in theory and computational methods for
  next-generation thermoelectric materials},\ }\href
  {https://doi.org/10.1063/5.0241645} {\bibfield  {journal} {\bibinfo
  {journal} {Appl. Phys. Rev.}\ }\textbf {\bibinfo {volume} {12}},\ \bibinfo
  {pages} {011339} (\bibinfo {year} {2025})}\BibitemShut {NoStop}%
\bibitem [{\citenamefont {Garmroudi}\ \emph {et~al.}(2025)\citenamefont
  {Garmroudi}, \citenamefont {Coulter}, \citenamefont {Serhiienko},
  \citenamefont {Di~Cataldo}, \citenamefont {Parzer}, \citenamefont {Riss},
  \citenamefont {Grasser}, \citenamefont {Stockinger}, \citenamefont
  {Khmelevskyi}, \citenamefont {Pryga}, \citenamefont {Wiendlocha},
  \citenamefont {Held}, \citenamefont {Mori}, \citenamefont {Bauer},
  \citenamefont {Georges},\ and\ \citenamefont {Pustogow}}]{GarmroudiPRX2025}%
  \BibitemOpen
  \bibfield  {author} {\bibinfo {author} {\bibfnamefont {F.}~\bibnamefont
  {Garmroudi}}, \bibinfo {author} {\bibfnamefont {J.}~\bibnamefont {Coulter}},
  \bibinfo {author} {\bibfnamefont {I.}~\bibnamefont {Serhiienko}}, \bibinfo
  {author} {\bibfnamefont {S.}~\bibnamefont {Di~Cataldo}}, \bibinfo {author}
  {\bibfnamefont {M.}~\bibnamefont {Parzer}}, \bibinfo {author} {\bibfnamefont
  {A.}~\bibnamefont {Riss}}, \bibinfo {author} {\bibfnamefont {M.}~\bibnamefont
  {Grasser}}, \bibinfo {author} {\bibfnamefont {S.}~\bibnamefont {Stockinger}},
  \bibinfo {author} {\bibfnamefont {S.}~\bibnamefont {Khmelevskyi}}, \bibinfo
  {author} {\bibfnamefont {K.}~\bibnamefont {Pryga}}, \bibinfo {author}
  {\bibfnamefont {B.}~\bibnamefont {Wiendlocha}}, \bibinfo {author}
  {\bibfnamefont {K.}~\bibnamefont {Held}}, \bibinfo {author} {\bibfnamefont
  {T.}~\bibnamefont {Mori}}, \bibinfo {author} {\bibfnamefont {E.}~\bibnamefont
  {Bauer}}, \bibinfo {author} {\bibfnamefont {A.}~\bibnamefont {Georges}},\
  and\ \bibinfo {author} {\bibfnamefont {A.}~\bibnamefont {Pustogow}},\
  }\bibfield  {title} {\bibinfo {title} {Topological flat-band-driven metallic
  thermoelectricity},\ }\href {https://doi.org/10.1103/PhysRevX.15.021054}
  {\bibfield  {journal} {\bibinfo  {journal} {Phys. Rev. X}\ }\textbf {\bibinfo
  {volume} {15}},\ \bibinfo {pages} {021054} (\bibinfo {year}
  {2025})}\BibitemShut {NoStop}%
\bibitem [{\citenamefont {Markov}\ \emph {et~al.}(2019)\citenamefont {Markov},
  \citenamefont {Rezaei}, \citenamefont {Sadeghi}, \citenamefont {Esfarjani},\
  and\ \citenamefont {Zebarjadi}}]{Markov2019}%
  \BibitemOpen
  \bibfield  {author} {\bibinfo {author} {\bibfnamefont {M.}~\bibnamefont
  {Markov}}, \bibinfo {author} {\bibfnamefont {S.~E.}\ \bibnamefont {Rezaei}},
  \bibinfo {author} {\bibfnamefont {S.~N.}\ \bibnamefont {Sadeghi}}, \bibinfo
  {author} {\bibfnamefont {K.}~\bibnamefont {Esfarjani}},\ and\ \bibinfo
  {author} {\bibfnamefont {M.}~\bibnamefont {Zebarjadi}},\ }\bibfield  {title}
  {\bibinfo {title} {Thermoelectric properties of semimetals},\ }\href
  {https://doi.org/10.1103/PhysRevMaterials.3.095401} {\bibfield  {journal}
  {\bibinfo  {journal} {Phys. Rev. Mater.}\ }\textbf {\bibinfo {volume} {3}},\
  \bibinfo {pages} {095401} (\bibinfo {year} {2019})}\BibitemShut {NoStop}%
\bibitem [{\citenamefont {Hosoi}\ \emph {et~al.}(2022)\citenamefont {Hosoi},
  \citenamefont {Tateishi}, \citenamefont {Matsuura},\ and\ \citenamefont
  {Ogata}}]{Hosoi2022}%
  \BibitemOpen
  \bibfield  {author} {\bibinfo {author} {\bibfnamefont {M.}~\bibnamefont
  {Hosoi}}, \bibinfo {author} {\bibfnamefont {I.}~\bibnamefont {Tateishi}},
  \bibinfo {author} {\bibfnamefont {H.}~\bibnamefont {Matsuura}},\ and\
  \bibinfo {author} {\bibfnamefont {M.}~\bibnamefont {Ogata}},\ }\bibfield
  {title} {\bibinfo {title} {Thin films of topological nodal line semimetals as
  a candidate for efficient thermoelectric converters},\ }\href
  {https://doi.org/10.1103/PhysRevB.105.085406} {\bibfield  {journal} {\bibinfo
   {journal} {Phys. Rev. B}\ }\textbf {\bibinfo {volume} {105}},\ \bibinfo
  {pages} {085406} (\bibinfo {year} {2022})}\BibitemShut {NoStop}%
\bibitem [{\citenamefont {Park}(2022)}]{JunsooPark_PRB2022}%
  \BibitemOpen
  \bibfield  {author} {\bibinfo {author} {\bibfnamefont {J.}~\bibnamefont
  {Park}},\ }\bibfield  {title} {\bibinfo {title} {Globally optimal band
  structure for thermoelectrics in realistic systems},\ }\href
  {https://doi.org/10.1103/PhysRevB.106.235105} {\bibfield  {journal} {\bibinfo
   {journal} {Phys. Rev. B}\ }\textbf {\bibinfo {volume} {106}},\ \bibinfo
  {pages} {235105} (\bibinfo {year} {2022})}\BibitemShut {NoStop}%
\bibitem [{\citenamefont {Hicks}\ and\ \citenamefont
  {Dresselhaus}(1993{\natexlab{a}})}]{Hick_1993}%
  \BibitemOpen
  \bibfield  {author} {\bibinfo {author} {\bibfnamefont {L.~D.}\ \bibnamefont
  {Hicks}}\ and\ \bibinfo {author} {\bibfnamefont {M.~S.}\ \bibnamefont
  {Dresselhaus}},\ }\bibfield  {title} {\bibinfo {title} {Effect of
  quantum-well structures on the thermoelectric figure of merit},\ }\href
  {http://link.aps.org/doi/10.1103/PhysRevB.47.12727} {\bibfield  {journal}
  {\bibinfo  {journal} {Phys. Rev. B}\ }\textbf {\bibinfo {volume} {47}},\
  \bibinfo {pages} {12727} (\bibinfo {year} {1993}{\natexlab{a}})}\BibitemShut
  {NoStop}%
\bibitem [{\citenamefont {Hicks}\ and\ \citenamefont
  {Dresselhaus}(1993{\natexlab{b}})}]{Hicks_PRB1993_1DZT}%
  \BibitemOpen
  \bibfield  {author} {\bibinfo {author} {\bibfnamefont {L.~D.}\ \bibnamefont
  {Hicks}}\ and\ \bibinfo {author} {\bibfnamefont {M.~S.}\ \bibnamefont
  {Dresselhaus}},\ }\bibfield  {title} {\bibinfo {title} {Thermoelectric figure
  of merit of a one-dimensional conductor},\ }\href
  {https://doi.org/10.1103/PhysRevB.47.16631} {\bibfield  {journal} {\bibinfo
  {journal} {Phys. Rev. B}\ }\textbf {\bibinfo {volume} {47}},\ \bibinfo
  {pages} {16631} (\bibinfo {year} {1993}{\natexlab{b}})}\BibitemShut {NoStop}%
\bibitem [{\citenamefont {Zou}\ \emph {et~al.}(2015)\citenamefont {Zou},
  \citenamefont {Chen}, \citenamefont {Huang}, \citenamefont {Xu},\ and\
  \citenamefont {Duan}}]{zxl_Nanoscale2015}%
  \BibitemOpen
  \bibfield  {author} {\bibinfo {author} {\bibfnamefont {X.}~\bibnamefont
  {Zou}}, \bibinfo {author} {\bibfnamefont {X.}~\bibnamefont {Chen}}, \bibinfo
  {author} {\bibfnamefont {H.}~\bibnamefont {Huang}}, \bibinfo {author}
  {\bibfnamefont {Y.}~\bibnamefont {Xu}},\ and\ \bibinfo {author}
  {\bibfnamefont {W.}~\bibnamefont {Duan}},\ }\bibfield  {title} {\bibinfo
  {title} {Enhanced thermoelectric figure of merit in thin gaas nanowires},\
  }\href {https://doi.org/10.1039/C5NR01892G} {\bibfield  {journal} {\bibinfo
  {journal} {Nanoscale}\ }\textbf {\bibinfo {volume} {7}},\ \bibinfo {pages}
  {8776} (\bibinfo {year} {2015})}\BibitemShut {NoStop}%
\bibitem [{\citenamefont {Chen}\ \emph {et~al.}(2013)\citenamefont {Chen},
  \citenamefont {Liu}, \citenamefont {Duan},\ and\ \citenamefont
  {Guo}}]{cxb2013}%
  \BibitemOpen
  \bibfield  {author} {\bibinfo {author} {\bibfnamefont {X.}~\bibnamefont
  {Chen}}, \bibinfo {author} {\bibfnamefont {D.}~\bibnamefont {Liu}}, \bibinfo
  {author} {\bibfnamefont {W.}~\bibnamefont {Duan}},\ and\ \bibinfo {author}
  {\bibfnamefont {H.}~\bibnamefont {Guo}},\ }\bibfield  {title} {\bibinfo
  {title} {Photon-assisted thermoelectric properties of noncollinear spin
  valves},\ }\href {http://link.aps.org/doi/10.1103/PhysRevB.87.085427}
  {\bibfield  {journal} {\bibinfo  {journal} {Phys. Rev. B}\ }\textbf {\bibinfo
  {volume} {87}},\ \bibinfo {pages} {085427} (\bibinfo {year}
  {2013})}\BibitemShut {NoStop}%
\bibitem [{\citenamefont {Mahan}\ and\ \citenamefont {Sofo}(1996)}]{Mahan1996}%
  \BibitemOpen
  \bibfield  {author} {\bibinfo {author} {\bibfnamefont {G.~D.}\ \bibnamefont
  {Mahan}}\ and\ \bibinfo {author} {\bibfnamefont {J.~O.}\ \bibnamefont
  {Sofo}},\ }\bibfield  {title} {{\bibinfo {title} {The
  best thermoelectric.}},\ }\href {https://doi.org/10.1073/pnas.93.15.7436}
  {\bibfield  {journal} {\bibinfo  {journal} {Proc. Natl. Acad. Sci. U.S.A.}\
  }\textbf {\bibinfo {volume} {93}},\ \bibinfo {pages} {7436} (\bibinfo {year}
  {1996})}\BibitemShut {NoStop}%
\bibitem [{\citenamefont {Fan}\ \emph {et~al.}(2011)\citenamefont {Fan},
  \citenamefont {Wang},\ and\ \citenamefont {Zheng}}]{Fan2011}%
  \BibitemOpen
  \bibfield  {author} {\bibinfo {author} {\bibfnamefont {Z.}~\bibnamefont
  {Fan}}, \bibinfo {author} {\bibfnamefont {H.-Q.}\ \bibnamefont {Wang}},\ and\
  \bibinfo {author} {\bibfnamefont {J.-C.}\ \bibnamefont {Zheng}},\ }\bibfield
  {title} {\bibinfo {title} {Searching for the best thermoelectrics through the
  optimization of transport distribution function},\ }\href
  {https://doi.org/10.1063/1.3563097} {\bibfield  {journal} {\bibinfo
  {journal} {J. Appl. Phys.}\ }\textbf {\bibinfo {volume} {109}},\ \bibinfo
  {pages} {073713} (\bibinfo {year} {2011})}\BibitemShut {NoStop}%
\bibitem [{\citenamefont {Zhou}\ \emph {et~al.}(2011)\citenamefont {Zhou},
  \citenamefont {Yang}, \citenamefont {Chen},\ and\ \citenamefont
  {Dresselhaus}}]{Zhou2011}%
  \BibitemOpen
  \bibfield  {author} {\bibinfo {author} {\bibfnamefont {J.}~\bibnamefont
  {Zhou}}, \bibinfo {author} {\bibfnamefont {R.}~\bibnamefont {Yang}}, \bibinfo
  {author} {\bibfnamefont {G.}~\bibnamefont {Chen}},\ and\ \bibinfo {author}
  {\bibfnamefont {M.~S.}\ \bibnamefont {Dresselhaus}},\ }\bibfield  {title}
  {\bibinfo {title} {Optimal bandwidth for high efficiency thermoelectrics},\
  }\href {https://doi.org/10.1103/PhysRevLett.107.226601} {\bibfield  {journal}
  {\bibinfo  {journal} {Phys. Rev. Lett.}\ }\textbf {\bibinfo {volume} {107}},\
  \bibinfo {pages} {226601} (\bibinfo {year} {2011})}\BibitemShut {NoStop}%
\bibitem [{\citenamefont {Jeong}\ \emph {et~al.}(2012)\citenamefont {Jeong},
  \citenamefont {Kim},\ and\ \citenamefont {Lundstrom}}]{Jeong2012}%
  \BibitemOpen
  \bibfield  {author} {\bibinfo {author} {\bibfnamefont {C.}~\bibnamefont
  {Jeong}}, \bibinfo {author} {\bibfnamefont {R.}~\bibnamefont {Kim}},\ and\
  \bibinfo {author} {\bibfnamefont {M.~S.}\ \bibnamefont {Lundstrom}},\
  }\bibfield  {title} {\bibinfo {title} {On the best bandstructure for
  thermoelectric performance: {{A Landauer}} perspective},\ }\href
  {https://doi.org/10.1063/1.4727855} {\bibfield  {journal} {\bibinfo
  {journal} {J. Appl. Phys.}\ }\textbf {\bibinfo {volume} {111}},\ \bibinfo
  {pages} {113707} (\bibinfo {year} {2012})}\BibitemShut {NoStop}%
\bibitem [{\citenamefont {Maassen}(2021)}]{Maassen2021}%
  \BibitemOpen
  \bibfield  {author} {\bibinfo {author} {\bibfnamefont {J.}~\bibnamefont
  {Maassen}},\ }\bibfield  {title} {\bibinfo {title} {Limits of thermoelectric
  performance with a bounded transport distribution},\ }\href
  {https://doi.org/10.1103/PhysRevB.104.184301} {\bibfield  {journal} {\bibinfo
   {journal} {Phys. Rev. B}\ }\textbf {\bibinfo {volume} {104}},\ \bibinfo
  {pages} {184301} (\bibinfo {year} {2021})}\BibitemShut {NoStop}%
\bibitem [{\citenamefont {Ding}\ \emph {et~al.}(2023)\citenamefont {Ding},
  \citenamefont {Chen}, \citenamefont {Xu},\ and\ \citenamefont
  {Duan}}]{DingSifan2023}%
  \BibitemOpen
  \bibfield  {author} {\bibinfo {author} {\bibfnamefont {S.}~\bibnamefont
  {Ding}}, \bibinfo {author} {\bibfnamefont {X.}~\bibnamefont {Chen}}, \bibinfo
  {author} {\bibfnamefont {Y.}~\bibnamefont {Xu}},\ and\ \bibinfo {author}
  {\bibfnamefont {W.}~\bibnamefont {Duan}},\ }\bibfield  {title} {\bibinfo
  {title} {The best thermoelectrics revisited in the quantum limit},\ }\href
  {https://doi.org/10.1038/s41524-023-01141-1} {\bibfield  {journal} {\bibinfo
  {journal} {npj Comput. Mater.}\ }\textbf {\bibinfo {volume} {9}},\ \bibinfo
  {pages} {189} (\bibinfo {year} {2023})}\BibitemShut {NoStop}%
\bibitem [{\citenamefont {Ioffe}(1957)}]{Ioffe1957}%
  \BibitemOpen
  \bibfield  {author} {\bibinfo {author} {\bibfnamefont {A.}~\bibnamefont
  {Ioffe}},\ }\href@noop {} {\emph {\bibinfo {title} {Semiconductor
  thermoelements, and Thermoelectric cooling}}}\ (\bibinfo  {publisher}
  {{Infosearch, ltd.}},\ \bibinfo {address} {London},\ \bibinfo {year}
  {1957})\BibitemShut {NoStop}%
\bibitem [{\citenamefont {Yan}\ \emph {et~al.}(2025)\citenamefont {Yan},
  \citenamefont {Cheng}, \citenamefont {Hu}, \citenamefont {Gao}, \citenamefont
  {Zou},\ and\ \citenamefont {Chen}}]{yan2025}%
  \BibitemOpen
  \bibfield  {author} {\bibinfo {author} {\bibfnamefont {K.}~\bibnamefont
  {Yan}}, \bibinfo {author} {\bibfnamefont {L.}~\bibnamefont {Cheng}}, \bibinfo
  {author} {\bibfnamefont {Y.}~\bibnamefont {Hu}}, \bibinfo {author}
  {\bibfnamefont {J.}~\bibnamefont {Gao}}, \bibinfo {author} {\bibfnamefont
  {X.}~\bibnamefont {Zou}},\ and\ \bibinfo {author} {\bibfnamefont
  {X.}~\bibnamefont {Chen}},\ }\bibfield  {title} {\bibinfo {title} {Giant
  tunneling magnetoresistance based on spin-valley-mismatched ferromagnetic
  metals},\ }\href {https://doi.org/10.1103/PhysRevLett.134.036302} {\bibfield
  {journal} {\bibinfo  {journal} {Phys. Rev. Lett.}\ }\textbf {\bibinfo
  {volume} {134}},\ \bibinfo {pages} {036302} (\bibinfo {year}
  {2025})}\BibitemShut {NoStop}%
\bibitem [{\citenamefont {Yu}\ and\ \citenamefont
  {Wang}(2015)}]{yuzhizhou_PRB2015}%
  \BibitemOpen
  \bibfield  {author} {\bibinfo {author} {\bibfnamefont {Z.}~\bibnamefont
  {Yu}}\ and\ \bibinfo {author} {\bibfnamefont {J.}~\bibnamefont {Wang}},\
  }\bibfield  {title} {\bibinfo {title} {Transport properties of
  ${\text{wse}}_{2}$ nanotube heterojunctions: A first-principles study},\
  }\href {https://doi.org/10.1103/PhysRevB.91.205431} {\bibfield  {journal}
  {\bibinfo  {journal} {Phys. Rev. B}\ }\textbf {\bibinfo {volume} {91}},\
  \bibinfo {pages} {205431} (\bibinfo {year} {2015})}\BibitemShut {NoStop}%
\bibitem [{\citenamefont {Bergfield}\ \emph {et~al.}(2010)\citenamefont
  {Bergfield}, \citenamefont {Solis},\ and\ \citenamefont
  {Stafford}}]{Bergfield_ACSNano2010}%
  \BibitemOpen
  \bibfield  {author} {\bibinfo {author} {\bibfnamefont {J.~P.}\ \bibnamefont
  {Bergfield}}, \bibinfo {author} {\bibfnamefont {M.~A.}\ \bibnamefont
  {Solis}},\ and\ \bibinfo {author} {\bibfnamefont {C.~A.}\ \bibnamefont
  {Stafford}},\ }\bibfield  {title} {\bibinfo {title} {Giant thermoelectric
  effect from transmission supernodes},\ }\href
  {https://doi.org/10.1021/nn100490g} {\bibfield  {journal} {\bibinfo
  {journal} {ACS Nano}\ }\textbf {\bibinfo {volume} {4}},\ \bibinfo {pages}
  {5314} (\bibinfo {year} {2010})}\BibitemShut {NoStop}%
\bibitem [{\citenamefont {Staring}\ \emph {et~al.}(1993)\citenamefont
  {Staring}, \citenamefont {Molenkamp}, \citenamefont {Alphenaar},
  \citenamefont {Houten}, \citenamefont {Buyk}, \citenamefont {Mabesoone},
  \citenamefont {Beenakker},\ and\ \citenamefont {Foxon}}]{Staring_EPL1993}%
  \BibitemOpen
  \bibfield  {author} {\bibinfo {author} {\bibfnamefont {A.~A.~M.}\
  \bibnamefont {Staring}}, \bibinfo {author} {\bibfnamefont {L.~W.}\
  \bibnamefont {Molenkamp}}, \bibinfo {author} {\bibfnamefont {B.~W.}\
  \bibnamefont {Alphenaar}}, \bibinfo {author} {\bibfnamefont {H.~v.}\
  \bibnamefont {Houten}}, \bibinfo {author} {\bibfnamefont {O.~J.~A.}\
  \bibnamefont {Buyk}}, \bibinfo {author} {\bibfnamefont {M.~A.~A.}\
  \bibnamefont {Mabesoone}}, \bibinfo {author} {\bibfnamefont {C.~W.~J.}\
  \bibnamefont {Beenakker}},\ and\ \bibinfo {author} {\bibfnamefont {C.~T.}\
  \bibnamefont {Foxon}},\ }\bibfield  {title} {\bibinfo {title}
  {Coulomb-blockade oscillations in the thermopower of a quantum dot},\ }\href
  {https://doi.org/10.1209/0295-5075/22/1/011} {\bibfield  {journal} {\bibinfo
  {journal} {Europhys. Lett.}\ }\textbf {\bibinfo {volume} {22}},\ \bibinfo
  {pages} {57} (\bibinfo {year} {1993})}\BibitemShut {NoStop}%
\bibitem [{\citenamefont {Leijnse}\ \emph {et~al.}(2010)\citenamefont
  {Leijnse}, \citenamefont {Wegewijs},\ and\ \citenamefont
  {Flensberg}}]{LeijnsePRB2010}%
  \BibitemOpen
  \bibfield  {author} {\bibinfo {author} {\bibfnamefont {M.}~\bibnamefont
  {Leijnse}}, \bibinfo {author} {\bibfnamefont {M.~R.}\ \bibnamefont
  {Wegewijs}},\ and\ \bibinfo {author} {\bibfnamefont {K.}~\bibnamefont
  {Flensberg}},\ }\bibfield  {title} {\bibinfo {title} {Nonlinear
  thermoelectric properties of molecular junctions with vibrational coupling},\
  }\href {https://doi.org/10.1103/PhysRevB.82.045412} {\bibfield  {journal}
  {\bibinfo  {journal} {Phys. Rev. B}\ }\textbf {\bibinfo {volume} {82}},\
  \bibinfo {pages} {045412} (\bibinfo {year} {2010})}\BibitemShut {NoStop}%
\bibitem [{\citenamefont {Muralidharan}\ and\ \citenamefont
  {Grifoni}(2012)}]{Muralidharan_PRB2012}%
  \BibitemOpen
  \bibfield  {author} {\bibinfo {author} {\bibfnamefont {B.}~\bibnamefont
  {Muralidharan}}\ and\ \bibinfo {author} {\bibfnamefont {M.}~\bibnamefont
  {Grifoni}},\ }\bibfield  {title} {\bibinfo {title} {Performance analysis of
  an interacting quantum dot thermoelectric setup},\ }\href
  {https://doi.org/10.1103/PhysRevB.85.155423} {\bibfield  {journal} {\bibinfo
  {journal} {Phys. Rev. B}\ }\textbf {\bibinfo {volume} {85}},\ \bibinfo
  {pages} {155423} (\bibinfo {year} {2012})}\BibitemShut {NoStop}%
\bibitem [{\citenamefont {Liu}\ \emph {et~al.}(2025)\citenamefont {Liu},
  \citenamefont {Bai}, \citenamefont {Wen}, \citenamefont {Lou}, \citenamefont
  {Jiang}, \citenamefont {Zhu}, \citenamefont {Liu}, \citenamefont {Li},
  \citenamefont {Shi}, \citenamefont {Liu}, \citenamefont {Wang}, \citenamefont
  {Zheng}, \citenamefont {Zhao}, \citenamefont {Qin}, \citenamefont {Liu},
  \citenamefont {Gao}, \citenamefont {Qin}, \citenamefont {Chang},
  \citenamefont {Chang},\ and\ \citenamefont {Zhao}}]{LiuShan_Science2025}%
  \BibitemOpen
  \bibfield  {author} {\bibinfo {author} {\bibfnamefont {S.}~\bibnamefont
  {Liu}}, \bibinfo {author} {\bibfnamefont {S.}~\bibnamefont {Bai}}, \bibinfo
  {author} {\bibfnamefont {Y.}~\bibnamefont {Wen}}, \bibinfo {author}
  {\bibfnamefont {J.}~\bibnamefont {Lou}}, \bibinfo {author} {\bibfnamefont
  {Y.}~\bibnamefont {Jiang}}, \bibinfo {author} {\bibfnamefont
  {Y.}~\bibnamefont {Zhu}}, \bibinfo {author} {\bibfnamefont {D.}~\bibnamefont
  {Liu}}, \bibinfo {author} {\bibfnamefont {Y.}~\bibnamefont {Li}}, \bibinfo
  {author} {\bibfnamefont {H.}~\bibnamefont {Shi}}, \bibinfo {author}
  {\bibfnamefont {S.}~\bibnamefont {Liu}}, \bibinfo {author} {\bibfnamefont
  {L.}~\bibnamefont {Wang}}, \bibinfo {author} {\bibfnamefont {J.}~\bibnamefont
  {Zheng}}, \bibinfo {author} {\bibfnamefont {Z.}~\bibnamefont {Zhao}},
  \bibinfo {author} {\bibfnamefont {Y.}~\bibnamefont {Qin}}, \bibinfo {author}
  {\bibfnamefont {Z.}~\bibnamefont {Liu}}, \bibinfo {author} {\bibfnamefont
  {X.}~\bibnamefont {Gao}}, \bibinfo {author} {\bibfnamefont {B.}~\bibnamefont
  {Qin}}, \bibinfo {author} {\bibfnamefont {C.}~\bibnamefont {Chang}}, \bibinfo
  {author} {\bibfnamefont {C.}~\bibnamefont {Chang}},\ and\ \bibinfo {author}
  {\bibfnamefont {L.-D.}\ \bibnamefont {Zhao}},\ }\bibfield  {title} {\bibinfo
  {title} {Quadruple-band synglisis enables high thermoelectric efficiency in
  earth-abundant tin sulfide crystals},\ }\href
  {https://doi.org/doi:10.1126/science.ado1133} {\bibfield  {journal} {\bibinfo
   {journal} {Science}\ }\textbf {\bibinfo {volume} {387}},\ \bibinfo {pages}
  {202} (\bibinfo {year} {2025})}\BibitemShut {NoStop}%
\bibitem [{\citenamefont {Jiang}\ and\ \citenamefont
  {Imry}(2017)}]{JiangJianhua_PRAppl2017}%
  \BibitemOpen
  \bibfield  {author} {\bibinfo {author} {\bibfnamefont {J.-H.}\ \bibnamefont
  {Jiang}}\ and\ \bibinfo {author} {\bibfnamefont {Y.}~\bibnamefont {Imry}},\
  }\bibfield  {title} {\bibinfo {title} {Enhancing thermoelectric performance
  using nonlinear transport effects},\ }\href
  {https://doi.org/10.1103/PhysRevApplied.7.064001} {\bibfield  {journal}
  {\bibinfo  {journal} {Phys. Rev. Appl.}\ }\textbf {\bibinfo {volume} {7}},\
  \bibinfo {pages} {064001} (\bibinfo {year} {2017})}\BibitemShut {NoStop}%
\bibitem [{\citenamefont {Zhou}\ \emph {et~al.}(2024)\citenamefont {Zhou},
  \citenamefont {Ding}, \citenamefont {Xu}, \citenamefont {Yang}, \citenamefont
  {Qiu}, \citenamefont {He},\ and\ \citenamefont {Ho}}]{HeJiaqing_NRP2024}%
  \BibitemOpen
  \bibfield  {author} {\bibinfo {author} {\bibfnamefont {Y.}~\bibnamefont
  {Zhou}}, \bibinfo {author} {\bibfnamefont {T.}~\bibnamefont {Ding}}, \bibinfo
  {author} {\bibfnamefont {G.}~\bibnamefont {Xu}}, \bibinfo {author}
  {\bibfnamefont {S.}~\bibnamefont {Yang}}, \bibinfo {author} {\bibfnamefont
  {C.-W.}\ \bibnamefont {Qiu}}, \bibinfo {author} {\bibfnamefont
  {J.}~\bibnamefont {He}},\ and\ \bibinfo {author} {\bibfnamefont {G.~W.}\
  \bibnamefont {Ho}},\ }\bibfield  {title} {\bibinfo {title} {Sustainable heat
  harvesting via thermal nonlinearity},\ }\href
  {https://doi.org/10.1038/s42254-024-00771-8} {\bibfield  {journal} {\bibinfo
  {journal} {Nat. Rev. Phys.}\ }\textbf {\bibinfo {volume} {6}},\ \bibinfo
  {pages} {769} (\bibinfo {year} {2024})}\BibitemShut {NoStop}%
\bibitem [{\citenamefont {Kodama}\ and\ \citenamefont
  {Taniguchi}(2024)}]{Kodama-PRB2024}%
  \BibitemOpen
  \bibfield  {author} {\bibinfo {author} {\bibfnamefont {Y.}~\bibnamefont
  {Kodama}}\ and\ \bibinfo {author} {\bibfnamefont {N.}~\bibnamefont
  {Taniguchi}},\ }\bibfield  {title} {\bibinfo {title} {Quantum coherent
  control of linear and nonlinear thermoelectricity in graphene nanostructure
  heat engines},\ }\href {https://doi.org/10.1103/PhysRevB.109.045412}
  {\bibfield  {journal} {\bibinfo  {journal} {Phys. Rev. B}\ }\textbf {\bibinfo
  {volume} {109}},\ \bibinfo {pages} {045412} (\bibinfo {year}
  {2024})}\BibitemShut {NoStop}%
\bibitem [{\citenamefont {S\'{a}nchez}\ and\ \citenamefont
  {L\'{o}pez}(2016)}]{Sanchez_CRPHYS2016}%
  \BibitemOpen
  \bibfield  {author} {\bibinfo {author} {\bibfnamefont {D.}~\bibnamefont
  {S\'{a}nchez}}\ and\ \bibinfo {author} {\bibfnamefont {R.}~\bibnamefont
  {L\'{o}pez}},\ }\bibfield  {title} {\bibinfo {title} {Nonlinear phenomena in
  quantum thermoelectrics and heat},\ }\href
  {https://doi.org/10.1016/j.crhy.2016.08.005} {\bibfield  {journal} {\bibinfo
  {journal} {Comptes Rendus. Physique}\ }\textbf {\bibinfo {volume} {17}},\
  \bibinfo {pages} {1060} (\bibinfo {year} {2016})}\BibitemShut {NoStop}%
\bibitem [{\citenamefont {Zebarjadi}\ \emph {et~al.}(2007)\citenamefont
  {Zebarjadi}, \citenamefont {Esfarjani},\ and\ \citenamefont
  {Shakouri}}]{Zebarjadi_APL2007}%
  \BibitemOpen
  \bibfield  {author} {\bibinfo {author} {\bibfnamefont {M.}~\bibnamefont
  {Zebarjadi}}, \bibinfo {author} {\bibfnamefont {K.}~\bibnamefont
  {Esfarjani}},\ and\ \bibinfo {author} {\bibfnamefont {A.}~\bibnamefont
  {Shakouri}},\ }\bibfield  {title} {\bibinfo {title} {Nonlinear peltier effect
  in semiconductors},\ }\href {https://doi.org/10.1063/1.2785154} {\bibfield
  {journal} {\bibinfo  {journal} {Appl. Phys. Lett.}\ }\textbf {\bibinfo
  {volume} {91}},\ \bibinfo {pages} {122104} (\bibinfo {year}
  {2007})}\BibitemShut {NoStop}%
\bibitem [{\citenamefont {Fast}\ \emph {et~al.}(2024)\citenamefont {Fast},
  \citenamefont {Lundstr\"{o}m}, \citenamefont {Dorsch}, \citenamefont
  {Samuelson}, \citenamefont {Burke}, \citenamefont {Samuelsson},\ and\
  \citenamefont {Linke}}]{Fast-PRL2024}%
  \BibitemOpen
  \bibfield  {author} {\bibinfo {author} {\bibfnamefont {J.}~\bibnamefont
  {Fast}}, \bibinfo {author} {\bibfnamefont {H.}~\bibnamefont {Lundstr\"{o}m}},
  \bibinfo {author} {\bibfnamefont {S.}~\bibnamefont {Dorsch}}, \bibinfo
  {author} {\bibfnamefont {L.}~\bibnamefont {Samuelson}}, \bibinfo {author}
  {\bibfnamefont {A.}~\bibnamefont {Burke}}, \bibinfo {author} {\bibfnamefont
  {P.}~\bibnamefont {Samuelsson}},\ and\ \bibinfo {author} {\bibfnamefont
  {H.}~\bibnamefont {Linke}},\ }\bibfield  {title} {\bibinfo {title} {Geometric
  symmetry breaking and nonlinearity can increase thermoelectric power},\
  }\href {https://doi.org/10.1103/PhysRevLett.133.116302} {\bibfield  {journal}
  {\bibinfo  {journal} {Phys. Rev. Lett.}\ }\textbf {\bibinfo {volume} {133}},\
  \bibinfo {pages} {116302} (\bibinfo {year} {2024})}\BibitemShut {NoStop}%
\bibitem [{\citenamefont {Marchegiani}\ \emph {et~al.}(2020)\citenamefont
  {Marchegiani}, \citenamefont {Braggio},\ and\ \citenamefont
  {Giazotto}}]{Marchegiani_PRL2020}%
  \BibitemOpen
  \bibfield  {author} {\bibinfo {author} {\bibfnamefont {G.}~\bibnamefont
  {Marchegiani}}, \bibinfo {author} {\bibfnamefont {A.}~\bibnamefont
  {Braggio}},\ and\ \bibinfo {author} {\bibfnamefont {F.}~\bibnamefont
  {Giazotto}},\ }\bibfield  {title} {\bibinfo {title} {Nonlinear
  thermoelectricity with electron-hole symmetric systems},\ }\href
  {https://doi.org/10.1103/PhysRevLett.124.106801} {\bibfield  {journal}
  {\bibinfo  {journal} {Phys. Rev. Lett.}\ }\textbf {\bibinfo {volume} {124}},\
  \bibinfo {pages} {106801} (\bibinfo {year} {2020})}\BibitemShut {NoStop}%
\bibitem [{\citenamefont {Germanese}\ \emph {et~al.}(2022)\citenamefont
  {Germanese}, \citenamefont {Paolucci}, \citenamefont {Marchegiani},
  \citenamefont {Braggio},\ and\ \citenamefont
  {Giazotto}}]{Germanese_NatNanotech2022}%
  \BibitemOpen
  \bibfield  {author} {\bibinfo {author} {\bibfnamefont {G.}~\bibnamefont
  {Germanese}}, \bibinfo {author} {\bibfnamefont {F.}~\bibnamefont {Paolucci}},
  \bibinfo {author} {\bibfnamefont {G.}~\bibnamefont {Marchegiani}}, \bibinfo
  {author} {\bibfnamefont {A.}~\bibnamefont {Braggio}},\ and\ \bibinfo {author}
  {\bibfnamefont {F.}~\bibnamefont {Giazotto}},\ }\bibfield  {title} {\bibinfo
  {title} {Bipolar thermoelectric josephson engine},\ }\href
  {https://doi.org/10.1038/s41565-022-01208-y} {\bibfield  {journal} {\bibinfo
  {journal} {Nat. Nanotechnol.}\ }\textbf {\bibinfo {volume} {17}},\ \bibinfo
  {pages} {1084} (\bibinfo {year} {2022})}\BibitemShut {NoStop}%
\bibitem [{\citenamefont {Arisawa}\ \emph {et~al.}(2024)\citenamefont
  {Arisawa}, \citenamefont {Fujimoto}, \citenamefont {Kikkawa},\ and\
  \citenamefont {Saitoh}}]{ArisawaNC2024}%
  \BibitemOpen
  \bibfield  {author} {\bibinfo {author} {\bibfnamefont {H.}~\bibnamefont
  {Arisawa}}, \bibinfo {author} {\bibfnamefont {Y.}~\bibnamefont {Fujimoto}},
  \bibinfo {author} {\bibfnamefont {T.}~\bibnamefont {Kikkawa}},\ and\ \bibinfo
  {author} {\bibfnamefont {E.}~\bibnamefont {Saitoh}},\ }\bibfield  {title}
  {\bibinfo {title} {Observation of nonlinear thermoelectric effect in
  moge/y3fe5o12},\ }\href {https://doi.org/10.1038/s41467-024-50115-4}
  {\bibfield  {journal} {\bibinfo  {journal} {Nat. Commun.}\ }\textbf {\bibinfo
  {volume} {15}},\ \bibinfo {pages} {6912} (\bibinfo {year}
  {2024})}\BibitemShut {NoStop}%
\bibitem [{\citenamefont {Tesser}\ \emph {et~al.}(2023)\citenamefont {Tesser},
  \citenamefont {Whitney},\ and\ \citenamefont
  {Splettstoesser}}]{whitney_PRA2023}%
  \BibitemOpen
  \bibfield  {author} {\bibinfo {author} {\bibfnamefont {L.}~\bibnamefont
  {Tesser}}, \bibinfo {author} {\bibfnamefont {R.~S.}\ \bibnamefont
  {Whitney}},\ and\ \bibinfo {author} {\bibfnamefont {J.}~\bibnamefont
  {Splettstoesser}},\ }\bibfield  {title} {\bibinfo {title} {Thermodynamic
  performance of hot-carrier solar cells: A quantum transport model},\ }\href
  {https://doi.org/10.1103/PhysRevApplied.19.044038} {\bibfield  {journal}
  {\bibinfo  {journal} {Phys. Rev. Appl.}\ }\textbf {\bibinfo {volume} {19}},\
  \bibinfo {pages} {044038} (\bibinfo {year} {2023})}\BibitemShut {NoStop}%
\bibitem [{\citenamefont {Whitney}(2013)}]{Whitney_PRB2013nonlinear}%
  \BibitemOpen
  \bibfield  {author} {\bibinfo {author} {\bibfnamefont {R.~S.}\ \bibnamefont
  {Whitney}},\ }\bibfield  {title} {\bibinfo {title} {Thermodynamic and quantum
  bounds on nonlinear dc thermoelectric transport},\ }\href
  {https://doi.org/10.1103/PhysRevB.87.115404} {\bibfield  {journal} {\bibinfo
  {journal} {Phys. Rev. B}\ }\textbf {\bibinfo {volume} {87}},\ \bibinfo
  {pages} {115404} (\bibinfo {year} {2013})}\BibitemShut {NoStop}%
\bibitem [{\citenamefont {Whitney}(2015{\natexlab{a}})}]{Whitney_PRB2015}%
  \BibitemOpen
  \bibfield  {author} {\bibinfo {author} {\bibfnamefont {R.~S.}\ \bibnamefont
  {Whitney}},\ }\bibfield  {title} {\bibinfo {title} {Finding the quantum
  thermoelectric with maximal efficiency and minimal entropy production at
  given power output},\ }\href {https://doi.org/10.1103/PhysRevB.91.115425}
  {\bibfield  {journal} {\bibinfo  {journal} {Phys. Rev. B}\ }\textbf {\bibinfo
  {volume} {91}},\ \bibinfo {pages} {115425} (\bibinfo {year}
  {2015}{\natexlab{a}})}\BibitemShut {NoStop}%
\bibitem [{\citenamefont {Giazotto}\ \emph {et~al.}(2006)\citenamefont
  {Giazotto}, \citenamefont {Heikkil\"{a}}, \citenamefont {Luukanen},
  \citenamefont {Savin},\ and\ \citenamefont {Pekola}}]{Giazotto_RMP2006}%
  \BibitemOpen
  \bibfield  {author} {\bibinfo {author} {\bibfnamefont {F.}~\bibnamefont
  {Giazotto}}, \bibinfo {author} {\bibfnamefont {T.~T.}\ \bibnamefont
  {Heikkil\"{a}}}, \bibinfo {author} {\bibfnamefont {A.}~\bibnamefont {Luukanen}},
  \bibinfo {author} {\bibfnamefont {A.~M.}\ \bibnamefont {Savin}},\ and\
  \bibinfo {author} {\bibfnamefont {J.~P.}\ \bibnamefont {Pekola}},\ }\bibfield
   {title} {\bibinfo {title} {Opportunities for mesoscopics in thermometry and
  refrigeration: Physics and applications},\ }\href
  {https://doi.org/10.1103/RevModPhys.78.217} {\bibfield  {journal} {\bibinfo
  {journal} {Rev. Mod. Phys.}\ }\textbf {\bibinfo {volume} {78}},\ \bibinfo
  {pages} {217} (\bibinfo {year} {2006})}\BibitemShut {NoStop}%
\bibitem [{\citenamefont {Datta}(1997)}]{Dattabook}%
  \BibitemOpen
  \bibfield  {author} {\bibinfo {author} {\bibfnamefont {S.}~\bibnamefont
  {Datta}},\ }\href@noop {} {\emph {\bibinfo {title} {Electronic transport in
  mesoscopic systems}}}\ (\bibinfo  {publisher} {Cambridge University Press},\
  \bibinfo {address} {UK},\ \bibinfo {year} {1997})\BibitemShut {NoStop}%
\bibitem [{\citenamefont {Yamamoto}\ and\ \citenamefont
  {Hatano}(2015)}]{Yamamoto_PRE2015}%
  \BibitemOpen
  \bibfield  {author} {\bibinfo {author} {\bibfnamefont {K.}~\bibnamefont
  {Yamamoto}}\ and\ \bibinfo {author} {\bibfnamefont {N.}~\bibnamefont
  {Hatano}},\ }\bibfield  {title} {\bibinfo {title} {Thermodynamics of the
  mesoscopic thermoelectric heat engine beyond the linear-response regime},\
  }\href {https://doi.org/10.1103/PhysRevE.92.042165} {\bibfield  {journal}
  {\bibinfo  {journal} {Phys. Rev. E}\ }\textbf {\bibinfo {volume} {92}},\
  \bibinfo {pages} {042165} (\bibinfo {year} {2015})}\BibitemShut {NoStop}%
\bibitem [{\citenamefont {Chen}\ \emph {et~al.}(2018)\citenamefont {Chen},
  \citenamefont {Liu},\ and\ \citenamefont {Duan}}]{cxb_small2018}%
  \BibitemOpen
  \bibfield  {author} {\bibinfo {author} {\bibfnamefont {X.}~\bibnamefont
  {Chen}}, \bibinfo {author} {\bibfnamefont {Y.}~\bibnamefont {Liu}},\ and\
  \bibinfo {author} {\bibfnamefont {W.}~\bibnamefont {Duan}},\ }\bibfield
  {title} {\bibinfo {title} {Thermal engineering in low-dimensional quantum
  devices: A tutorial review of nonequilibrium green's function methods},\
  }\href {https://doi.org/doi:10.1002/smtd.201700343} {\bibfield  {journal}
  {\bibinfo  {journal} {Small Methods}\ }\textbf {\bibinfo {volume} {2}},\
  \bibinfo {pages} {1700343} (\bibinfo {year} {2018})}\BibitemShut {NoStop}%
\bibitem [{\citenamefont {Hu}\ \emph {et~al.}(2025)\citenamefont {Hu},
  \citenamefont {Xu}, \citenamefont {Yan}, \citenamefont {Xiao},\ and\
  \citenamefont {Chen}}]{Hu2025}%
  \BibitemOpen
  \bibfield  {author} {\bibinfo {author} {\bibfnamefont {Y.}~\bibnamefont
  {Hu}}, \bibinfo {author} {\bibfnamefont {Y.}~\bibnamefont {Xu}}, \bibinfo
  {author} {\bibfnamefont {K.}~\bibnamefont {Yan}}, \bibinfo {author}
  {\bibfnamefont {W.-H.}\ \bibnamefont {Xiao}},\ and\ \bibinfo {author}
  {\bibfnamefont {X.}~\bibnamefont {Chen}},\ }\bibfield  {title} {\bibinfo
  {title} {Exactly solvable mobility edges for phonons in one-dimensional
  quasiperiodic chains},\ }\href {https://doi.org/10.1021/acs.nanolett.4c05346}
  {\bibfield  {journal} {\bibinfo  {journal} {Nano Lett.}\ }\textbf {\bibinfo
  {volume} {25}},\ \bibinfo {pages} {2219} (\bibinfo {year}
  {2025})}\BibitemShut {NoStop}%
\bibitem [{\citenamefont {Ewing}(1910)}]{Ewing1910}%
  \BibitemOpen
  \bibfield  {author} {\bibinfo {author} {\bibfnamefont {J.~A.}\ \bibnamefont
  {Ewing}},\ }\href {http://archive.org/details/cu31924004249532} {\emph
  {\bibinfo {title} {The Steam Engine and Other Heat-Engines}}}\ (\bibinfo
  {publisher} {{Cambridge [Eng.] University Press}},\ \bibinfo {year}
  {1910})\BibitemShut {NoStop}%
\bibitem [{\citenamefont {Hershfield}\ \emph {et~al.}(2013)\citenamefont
  {Hershfield}, \citenamefont {Muttalib},\ and\ \citenamefont
  {Nartowt}}]{Nartowt_PRB2013}%
  \BibitemOpen
  \bibfield  {author} {\bibinfo {author} {\bibfnamefont {S.}~\bibnamefont
  {Hershfield}}, \bibinfo {author} {\bibfnamefont {K.~A.}\ \bibnamefont
  {Muttalib}},\ and\ \bibinfo {author} {\bibfnamefont {B.~J.}\ \bibnamefont
  {Nartowt}},\ }\bibfield  {title} {\bibinfo {title} {Nonlinear thermoelectric
  transport: A class of nanodevices for high efficiency and large power
  output},\ }\href {https://doi.org/10.1103/PhysRevB.88.085426} {\bibfield
  {journal} {\bibinfo  {journal} {Phys. Rev. B}\ }\textbf {\bibinfo {volume}
  {88}},\ \bibinfo {pages} {085426} (\bibinfo {year} {2013})}\BibitemShut
  {NoStop}%
\bibitem [{\citenamefont {Whitney}(2015{\natexlab{b}})}]{Whitney2015}%
  \BibitemOpen
  \bibfield  {author} {\bibinfo {author} {\bibfnamefont {R.~S.}\ \bibnamefont
  {Whitney}},\ }\bibfield  {title} {{\bibinfo {title}
  {Finding the quantum thermoelectric with maximal efficiency and minimal
  entropy production at given power output}},\ }\href
  {https://doi.org/10.1103/PhysRevB.91.115425} {\bibfield  {journal} {\bibinfo
  {journal} {Phys. Rev. B}\ }\textbf {\bibinfo {volume} {91}},\ \bibinfo
  {pages} {115425} (\bibinfo {year} {2015}{\natexlab{b}})}\BibitemShut
  {NoStop}%
\bibitem [{\citenamefont {Karbaschi}\ \emph {et~al.}(2016)\citenamefont
  {Karbaschi}, \citenamefont {Lov\'{e}n}, \citenamefont {Courteaut}, \citenamefont
  {Wacker},\ and\ \citenamefont {Leijnse}}]{Karbaschi_PRB2016}%
  \BibitemOpen
  \bibfield  {author} {\bibinfo {author} {\bibfnamefont {H.}~\bibnamefont
  {Karbaschi}}, \bibinfo {author} {\bibfnamefont {J.}~\bibnamefont {Lov\'{e}n}},
  \bibinfo {author} {\bibfnamefont {K.}~\bibnamefont {Courteaut}}, \bibinfo
  {author} {\bibfnamefont {A.}~\bibnamefont {Wacker}},\ and\ \bibinfo {author}
  {\bibfnamefont {M.}~\bibnamefont {Leijnse}},\ }\bibfield  {title} {\bibinfo
  {title} {Nonlinear thermoelectric efficiency of superlattice-structured
  nanowires},\ }\href@noop {} {\bibfield  {journal} {\bibinfo  {journal} {Phys.
  Rev. B}\ }\textbf {\bibinfo {volume} {94}},\ \bibinfo {pages} {115414}
  (\bibinfo {year} {2016})}\BibitemShut {NoStop}%
\bibitem [{\citenamefont {Christen}\ and\ \citenamefont
  {B\"{u}ttiker}(1996)}]{ChristenEPL1996}%
  \BibitemOpen
  \bibfield  {author} {\bibinfo {author} {\bibfnamefont {T.}~\bibnamefont
  {Christen}}\ and\ \bibinfo {author} {\bibfnamefont {M.}~\bibnamefont
  {B\"{u}ttiker}},\ }\bibfield  {title} {\bibinfo {title} {Gauge-invariant
  nonlinear electric transport in mesoscopic conductors},\ }\href
  {https://doi.org/10.1209/epl/i1996-00145-8} {\bibfield  {journal} {\bibinfo
  {journal} {Europhys. Lett.}\ }\textbf {\bibinfo {volume} {35}},\ \bibinfo
  {pages} {523} (\bibinfo {year} {1996})}\BibitemShut {NoStop}%
\bibitem [{\citenamefont {S\'{a}nchez}\ and\ \citenamefont
  {L\'{o}pez}(2013)}]{SanchezPRL2013}%
  \BibitemOpen
  \bibfield  {author} {\bibinfo {author} {\bibfnamefont {D.}~\bibnamefont
  {S\'{a}nchez}}\ and\ \bibinfo {author} {\bibfnamefont {R.}~\bibnamefont
  {L\'{o}pez}},\ }\bibfield  {title} {\bibinfo {title} {Scattering theory of
  nonlinear thermoelectric transport},\ }\href
  {https://doi.org/10.1103/PhysRevLett.110.026804} {\bibfield  {journal}
  {\bibinfo  {journal} {Physical Review Letters}\ }\textbf {\bibinfo {volume}
  {110}},\ \bibinfo {pages} {026804} (\bibinfo {year} {2013})},\ \bibinfo
  {note} {pRL}\BibitemShut {NoStop}%
\bibitem [{\citenamefont {Meair}\ and\ \citenamefont
  {Jacquod}(2013{\natexlab{a}})}]{MeairJPCM2013}%
  \BibitemOpen
  \bibfield  {author} {\bibinfo {author} {\bibfnamefont {J.}~\bibnamefont
  {Meair}}\ and\ \bibinfo {author} {\bibfnamefont {P.}~\bibnamefont
  {Jacquod}},\ }\bibfield  {title} {\bibinfo {title} {Scattering theory of
  nonlinear thermoelectricity in quantum coherent conductors},\ }\href
  {https://doi.org/10.1088/0953-8984/25/8/082201} {\bibfield  {journal}
  {\bibinfo  {journal} {Journal of Physics: Condensed Matter}\ }\textbf
  {\bibinfo {volume} {25}},\ \bibinfo {pages} {082201} (\bibinfo {year}
  {2013}{\natexlab{a}})}\BibitemShut {NoStop}%
\bibitem [{\citenamefont {Snyder}\ and\ \citenamefont
  {Toberer}(2008)}]{Snyder2008}%
  \BibitemOpen
  \bibfield  {author} {\bibinfo {author} {\bibfnamefont {G.~J.}\ \bibnamefont
  {Snyder}}\ and\ \bibinfo {author} {\bibfnamefont {E.~S.}\ \bibnamefont
  {Toberer}},\ }\bibfield  {title} {\bibinfo {title} {Complex thermoelectric
  materials},\ }\href {http://dx.doi.org/10.1038/nmat2090} {\bibfield
  {journal} {\bibinfo  {journal} {Nat. Mater.}\ }\textbf {\bibinfo {volume}
  {7}},\ \bibinfo {pages} {105} (\bibinfo {year} {2008})}\BibitemShut {NoStop}%
\bibitem [{\citenamefont {Meair}\ and\ \citenamefont
  {Jacquod}(2013{\natexlab{b}})}]{JPCM2013}%
  \BibitemOpen
  \bibfield  {author} {\bibinfo {author} {\bibfnamefont {J.}~\bibnamefont
  {Meair}}\ and\ \bibinfo {author} {\bibfnamefont {P.}~\bibnamefont
  {Jacquod}},\ }\bibfield  {title} {\bibinfo {title} {Scattering theory of
  nonlinear thermoelectricity in quantum coherent conductors},\ }\href@noop {}
  {\bibfield  {journal} {\bibinfo  {journal} {J. Phys.: Condens. Matter}\
  }\textbf {\bibinfo {volume} {25}},\ \bibinfo {pages} {082201} (\bibinfo
  {year} {2013}{\natexlab{b}})}\BibitemShut {NoStop}%
\end{thebibliography}

%

\end{document}